\documentclass[aps,prd,twocolumn,superscriptaddress,amsmath,amssymb]{revtex4-2}
\usepackage{graphicx} %
\usepackage{dcolumn} %
\usepackage{xcolor} %
\usepackage{hyperref} %
\usepackage[utf8]{inputenc} %
\usepackage[english]{babel} %
\usepackage{orcidlink} %
\usepackage{physics}
\usepackage{multirow}
\usepackage[caption=false]{subfig}
\graphicspath{{figures/}} %

\input{belle2-symbols}

\newcommand{\sigTrgEffEG}{99.1\%}
\newcommand{\sigTrgEffMG}{98.8\%}
\newcommand{\sigTrgEffEP}{99.5\%}
\newcommand{\sigTrgEffMP}{98.7\%}

\newcommand{\dr}{1}
\newcommand{\dz}{3}
\newcommand{\EThreG}{100}
\newcommand{\EThreP}{50}
\newcommand{\EThreBrem}{20}
\newcommand{\CDCAcceptanceLow}{-0.866}
\newcommand{\CDCAcceptanceHigh}{0.956}
\newcommand{\clusterT}{200}
\newcommand{\bremRadian}{0.15}

\newcommand{\PIDThre}{0.9}
\newcommand{\ePIDEff}{92.8\%}
\newcommand{\muPIDEff}{92.6\%}
\newcommand{\ePIDFake}{0.2\%}
\newcommand{\muPIDFake}{5.5\%}
\newcommand{\tagPIDThre}{0.5}

\newcommand{\maxOpenAngle}{175}
\newcommand{\ECLEnergy}{10}
\newcommand{\ECLTrackEnergy}{5.6}

\newcommand{\etaMLowG}{512}
\newcommand{\etaMHighG}{561}

\newcommand{\thrustLowEG}{0.88}
\newcommand{\thrustLowMG}{0.89}
\newcommand{\thrustHighG}{0.96}
\newcommand{\missAngleLow}{0.4}
\newcommand{\missAngleHigh}{2.65}
\newcommand{\nGammaSigLowG}{2}
\newcommand{\nGammaSigHighG}{3}
\newcommand{\cosEtaLeptonLow}{0.5}
\newcommand{\cosEtaLeptonHigh}{0.82}
\newcommand{\tagMomentumEG}{0.4}
\newcommand{\tagMomentumMG}{0.45}
\newcommand{\etaMomentumEG}{0.8}
\newcommand{\etaMomentumMG}{1.25}
\newcommand{\etaCosEG}{0.8}

\newcommand{\nGammaTagMG}{6}
\newcommand{\relBkgSuppRateEG}{99.6\%}
\newcommand{\relBkgSuppRateMG}{99.5\%}
\newcommand{\absSigEffEG}{15.6\%}
\newcommand{\absSigEffMG}{15.1\%}
\newcommand{\nBkgEG}{700}
\newcommand{\nBkgMG}{300}
\newcommand{\bdtRIttqq}{7}
\newcommand{\bdtRIee}{100}
\newcommand{\bdtRImm}{1}
\newcommand{\SREG}{2.7}
\newcommand{\SRMG}{2.9}
\newcommand{\BREG}{5.9}
\newcommand{\BRMG}{3.4}
\newcommand{\SRPBDT}{0.98}
\newcommand{\bdtRelBkgSuppRateEG}{99.6\%}
\newcommand{\bdtRelBkgSuppRateMG}{97.7\%}
\newcommand{\bdtSRAbsSigEffEG}{9.37\%}
\newcommand{\bdtSRAbsSigEffMG}{9.84\%}

\newcommand{\etaMLowP}{532}
\newcommand{\etaMHighP}{562}
\newcommand{\piMLowP}{115}
\newcommand{\piMHighP}{152}
\newcommand{\thrustLowP}{0.89}
\newcommand{\thrustHighP}{0.97}
\newcommand{\missPLowP}{1.0}
\newcommand{\nGammaSigLowMP}{1}
\newcommand{\nGammaSigHighP}{7}
\newcommand{\nGammaTagHighP}{5}
\newcommand{\fakePhotonSuppEP}{0.7}
\newcommand{\fakePhotonSuppMP}{0.85}
\newcommand{\EeEP}{0.39}
\newcommand{\relBkgSuppRateEP}{99.4\%}
\newcommand{\relBkgSuppRateMP}{96.2\%}
\newcommand{\absSigEffEP}{10.6\%}
\newcommand{\absSigEffMP}{13.0\%}
\newcommand{\SREP}{5.8}
\newcommand{\SRMP}{2.8}
\newcommand{\SRAbsSigEffEP}{8.75\%}
\newcommand{\SRAbsSigEffMP}{9.72\%}

\newcommand{\relPIDErrUpEG}{+0.42}
\newcommand{\relPIDErrDnEG}{-0.41}

\newcommand{\relPIDErrUpMG}{+0.45}
\newcommand{\relPIDErrDnMG}{-0.55}

\newcommand{\relPIDErrUpEP}{+0.46}
\newcommand{\relPIDErrDnEP}{-0.44}

\newcommand{\relPIDErrUpMP}{+0.43}
\newcommand{\relPIDErrDnMP}{-0.50}

\newcommand{\relTrackingErr}{0.27}
\newcommand{\relTrackingErrG}{0.54}
\newcommand{\relTrackingErrP}{1.08}

\newcommand{\relTrgErrEG}{1.09}
\newcommand{\relTrgErrMG}{1.15}
\newcommand{\relTrgErrEP}{0.73}
\newcommand{\relTrgErrMP}{0.77}

\newcommand{\relEtaErrEG}{2.91}
\newcommand{\relEtaErrMG}{2.94}
\newcommand{\relEtaErrEP}{5.97}
\newcommand{\relEtaErrMP}{5.66}

\newcommand{\relBDTErrE}{2.66}
\newcommand{\relBDTErrM}{3.02}

\newcommand{\relFakeErrEP}{2.34}
\newcommand{\relFakeErrMP}{2.35}

\newcommand{\relMCStatsErrEG}{0.22}
\newcommand{\relMCStatsErrMG}{0.22}
\newcommand{\relMCStatsErrEP}{0.22}
\newcommand{\relMCStatsErrMP}{0.20}

\newcommand{\ABCDpBDTCut}{0.2}
\newcommand{\ABCDDeltaCut}{7.0}
\newcommand{\nAE}{7}
\newcommand{\nBE}{0}
\newcommand{\nCE}{2}
\newcommand{\nAM}{6}
\newcommand{\nBM}{3}
\newcommand{\nCM}{0}

\newcommand{\nExpNomEG}{0.22}
\newcommand{\nExpErrUpEG}{+0.54}
\newcommand{\nExpErrDnEG}{-0.18}

\newcommand{\nExpNomMG}{0.36}
\newcommand{\nExpErrUpMG}{+0.83}
\newcommand{\nExpErrDnMG}{-0.28}

\newcommand{\nExpNomEP}{0.06}
\newcommand{\nExpErrUpEP}{+0.09}
\newcommand{\nExpErrDnEP}{-0.04}
\newcommand{\nExpNomMP}{0.28}
\newcommand{\nExpErrUpMP}{+0.09}
\newcommand{\nExpErrDnMP}{-0.08}

\newcommand{\upperLimitElectron}{5.1\times10^{-8}}
\newcommand{\upperLimitMu}{4.8\times10^{-8}}
\newcommand{\upperLimitElectronObs}{1.0\times10^{-7}}
\newcommand{\upperLimitMuObs}{4.7\times10^{-8}}

\makeatletter
\def\fnum@figure{FIG.~\thefigure}
\def\fnum@table{TABLE~\thetable}
\makeatother

\begin{document}

\title{Search for the lepton-flavor violating decays $\tau^{-} \to \ell^{-}\eta$ at Belle II}
  \author{M.~Abumusabh\,\orcidlink{0009-0004-1031-5425}} %
  \author{I.~Adachi\,\orcidlink{0000-0003-2287-0173}} %
  \author{A.~Aggarwal\,\orcidlink{0000-0002-5623-3896}} %
  \author{H.~Ahmed\,\orcidlink{0000-0003-3976-7498}} %
  \author{Y.~Ahn\,\orcidlink{0000-0001-6820-0576}} %
  \author{H.~Aihara\,\orcidlink{0000-0002-1907-5964}} %
  \author{M.~Akdag\,\orcidlink{0009-0004-3728-1077}} %
  \author{N.~Akopov\,\orcidlink{0000-0002-4425-2096}} %
  \author{A.~Akram\,\orcidlink{0000-0003-0198-5852}} %
  \author{S.~Alghamdi\,\orcidlink{0000-0001-7609-112X}} %
% ...
%
\collaboration{The Belle II Collaboration}

\begin{abstract}
We present a search for the lepton flavor violating decay
$\tau^{-} \to \ell^{-}\eta$, where $\ell^{-}$ represents either $e^{-}$ or $\mu^{-}$.
We use $428~\mathrm{fb^{-1}}$ of data collected by the Belle II detector at the SuperKEKB asymmetric-energy $e^{+}e^{-}$ collider.
The $\eta$ mesons are reconstructed through the decay channels $\eta \to \gamma \gamma$ and $\eta \to \pi^{+}\pi^{-}\pi^{0}$.
We find no excess above background.
We calculate the upper limits at the $90\%$ confidence level using the observed data.
The observed upper limits on the branching fractions are
$\mathcal{B}(\tau^{-} \to e^{-}\eta) < \upperLimitElectronObs$ and $\mathcal{B}(\tau^{-} \to \mu^{-}\eta) < \upperLimitMuObs$.
The latter is the most stringent limit to date for the muon mode.
\end{abstract}

\maketitle

\section{Introduction}
Lepton flavor violation (LFV) is forbidden in the Standard Model (SM) when neutrinos are massless.
However, the discovery of neutrino oscillations established that neutrinos have mass.
This implies that LFV can occur through neutrino exchange but with branching fractions of less than $10^{-50}$~\cite{Calibbi:2017uvl}, far below the sensitivity of experiments.
However, some scenarios beyond the Standard Model (BSM) predict a sizeable enhancement of these branching fractions.
LFV searches in the $\tau^-$ sector have been performed in several $\tau^-$ decay modes
(pure leptonic, radiative, semileptonic, and lepton/baryon-number-violating decays) but no significant evidence for these decays has been observed~\cite{HeavyFlavorAveragingGroupHFLAV:2024ctg}.

One representative LFV process is the decay $\tau^- \to \ell^- \eta$, where $\ell^- = e^-,\,\mu^-$.
For this mode, several models --- the leptoquark hypothesis, the Littlest Higgs model with $T$-parity, and a combined type I and type III seesaw model --- predict branching fractions at the level of $10^{-8}$~\cite{Benbrik:2008ik,Blanke:2009am,Arhrib:2009xf},
which are within the sensitivity of existing high-luminosity $\tau$-lepton experiments.
These $\tau^-\to\ell^-\eta$ modes have already been studied by several experiments, including CLEO~\cite{CLEO:1997gxa}, BaBar~\cite{BaBar:2006jhm}, and \belle.
Using data corresponding to $401~\mathrm{fb}^{-1}$, \belle~\cite{Belle:2007cio} has set the most stringent upper limits on these decay modes, $9.2 \times 10^{-8}$ and $6.5 \times 10^{-8}$ for the electron and muon channels, respectively.

We use a sample of events recorded by the Belle~II detector~\cite{Abe:2010gxa} at the SuperKEKB asymmetric-energy $e^+e^-$ collider~\cite{Akai:2018mbz}.
The data correspond to $428~\mathrm{fb}^{-1}$ collected from 2019 to 2022, during Run1~\cite{Belle-II:2024vuc}.
The integrated luminosities are $365~\mathrm{fb^{-1}}$, $43~\mathrm{fb^{-1}}$, and $20~\mathrm{fb^{-1}}$ for the data collected at center-of-mass energies at the $\Upsilon(4S)$ resonance, just below the $\Upsilon(4S)$ resonance, and near the $\Upsilon(5S)$ resonance, respectively.
Signal candidates are reconstructed as $\tau^- \to \ell^- \eta(\to \gamma\gamma)$ and $\tau^- \to \ell^- \eta(\to \pi^+ \pi^- \pi^0)$,
while the other (tag side) $\tau^+$ in the event must be reconstructed in a one-prong decay mode.
Charge-conjugate modes are implied throughout this paper.

\section{Belle~II Detector and Simulations}
The Belle~II detector~\cite{Abe:2010gxa} is a general-purpose cylindrical spectrometer that covers most of the $4\pi$ solid angle.
The $z$-axis is defined along the symmetry axis of the detector, with its positive direction approximately aligned with the electron beam direction.
The polar angle $\theta$ is measured with respect to the positive $z$-axis.
The innermost part of the detector consists of two layers of a silicon pixel detector and four layers of a double-sided silicon strip detector (SVD).
Only 15\% of the second layer of the silicon pixel detector was installed when the data were taken.
The central drift chamber (CDC) surrounds the silicon detectors and, together with them, is used to reconstruct the trajectories of charged particles.
The SVD and the CDC also provide particle identification (PID) information through measurements of $dE/dx$.
The time-of-propagation detector and the aerogel ring-imaging Cherenkov detector are placed outside the CDC.
They provide additional PID information.
The surrounding electromagnetic calorimeter (ECL) measures the energy and timing of photons and electrons.
Outside the ECL, a 1.5~T superconducting solenoid is installed, and the $K_L^0$ and muon detector is embedded in the flux-return iron.

Monte Carlo (MC) simulated samples, generated with the basf2 framework~\cite{Kuhr:2018lps}, are used to evaluate the signal efficiency, optimize the event selection, and estimate the residual backgrounds.
The beam backgrounds are taken from delayed Bhabha triggered events and overlaid on the simulated events.
The generic MC samples and their generators are described below.
We use the \kkmc generator~\cite{Jadach:1999vf} to simulate tau-pair production and \tauola~\cite{Jadach:1990mz} for $\tau$ decays.
\kkmc is also used to simulate the $e^+e^- \to \mu^+ \mu^- (\gamma)$ and $e^+e^- \to q\bar{q}$ processes, where $q$ denotes $u$, $d$, $s$, or $c$ quarks.
The fragmentation of the $q\bar{q}$ pair is modeled using \pythia~\cite{Sjostrand:2014zea}.
The $e^+e^- \to b\bar{b}$ process is modeled using \evtgen~\cite{Lange:2001uf}.
For $e^+e^- \to e^+ e^- (\gamma)$ events, we use the BabaYaga@NLO generator~\cite{CarloniCalame:2011aa}.
The AAFH~\cite{BERENDS1986285} and TREPS~\cite{Uehara:1996bgt} generators are used to simulate
$e^+e^- \to \ell'^+ \ell'^- \ell''^+ \ell''^-$ and $e^+e^- \to e^+e^- h^+ h^-$ processes, respectively,
where $\ell'^\pm$ and $\ell''^\pm$ denote electron, muon, or tau lepton, and $h^\pm$ denotes a pion, kaon, or proton.
Final-state radiation is simulated using \photos~\cite{Barberio:1990ms}, and detector responses are modeled using the \geant~\cite{Agostinelli:2002hh} framework.
The MC samples correspond to four times the size of the data sample, except for the $e^+e^- \to \ell'^+ \ell'^- \ell''^+ \ell''^-$ and $e^+e^- \to e^+e^- h^+ h^-$ samples, which correspond to the same effective luminosity as the data.
For the $e^+e^- \to e^+ e^- (\gamma)$ process, only 10\% of the data luminosity is simulated.

To study the signal decays, we generate 10 million $e^+e^- \to \tau^+\tau^-$ events using \kkmc and \tauola,
in which one $\tau$ decays as $\tau^- \to e^-\eta$ or $\tau^- \to \mu^-\eta$ according to a uniform phase-space distribution.
In these samples, one ($\tau^-$ or $\tau^+$) undergoes the signal decay, while the other  ($\tau^+$ or $\tau^-$) decays through known (generic) processes according to Ref.~\cite{ParticleDataGroup:2026mpi}.

\section{Event Reconstruction}

Events are required to satisfy the standard Belle~II Level-1 trigger conditions used for physics data taking.
The hardware trigger decision is primarily based on the reconstructed-track information from the CDC, as well as on the energy deposits and their topologies in the ECL.
The trigger efficiencies for our signal samples, estimated from signal MC, are $\sigTrgEffEG$ ($\sigTrgEffMG$) and $\sigTrgEffEP$ ($\sigTrgEffMP$) for the
$e^- \eta(\to \gamma\gamma)$ ($\mu^- \eta(\to \gamma\gamma)$) and $e^- \eta(\to \pi^+ \pi^- \pi^0)$ ($\mu^- \eta(\to \pi^+ \pi^- \pi^0)$) modes, respectively.

Charged particles are required to originate near the center of the interaction region (IP),
with the transverse and longitudinal distance of their point of closest approach to the IP satisfying $dr < \dr~\mathrm{cm}$ and $|dz| < \dz~\mathrm{cm}$, respectively.

Photons are defined as energy clusters in the ECL not associated with any charged track and having energy $E > \EThreG~\mathrm{MeV}$ for $\ell^- \eta(\to \gamma\gamma)$ and $E > \EThreP~\mathrm{MeV}$ for $\ell^- \eta(\to \pi^+ \pi^- \pi^0)$.
The latter threshold is lower to increase the signal efficiency.
All photon candidates must be in the angular acceptance of the CDC, $\CDCAcceptanceLow < \cos\theta < \CDCAcceptanceHigh$, and have an ECL cluster time within $\clusterT~\mathrm{ns}$ of the $e^+e^-$ collision time.

The thrust axis $\hat{t}$ is defined as the unit vector that maximizes the thrust value $T$,
\begin{equation}
T = \max_{\hat{t}} \left( \frac{\sum_{i} |\mathbf{p}_{i}^{\mathrm{CM}} \cdot \hat{t}|}{\sum_{i} |\mathbf{p}_{i}^{\mathrm{CM}}|} \right).
\end{equation}
where the sum runs over all the charged and neutral particles and $\mathbf{p}_i^{\mathrm{CM}}$ denotes the momentum in the center-of-mass (CM) frame of the $i^{th}$ particle.
The plane perpendicular to the thrust axis is used to divide the CM frame into two hemispheres.
The signal-side hemisphere must contain either one or three charged tracks, as expected from $\tau^- \to \ell^- \eta$ decays,
while the tag-side hemisphere must have a single charged track as expected from a one-prong $\tau$ decay.

Muon identification is based on a likelihood ratio defined as $\mathcal{P}_\mu = \mathcal{L}_\mu/\sum_j \mathcal{L}_j$,
where $\mathcal{L}_j$ denotes the likelihood computed using all subdetectors except the SVD under the particle hypothesis
$j = e$, $\mu$, $\pi$, $K$, $p$ (proton), or $d$ (deuteron).
The signal-side muon is required to satisfy $\mathcal{P}_\mu > \PIDThre$, resulting in an efficiency of $\muPIDEff$ and a pion-misidentification rate of $\muPIDFake$.

Electron identification uses a boosted decision tree (BDT) classifier trained using ECL-based variables, together with information from other subdetectors~\cite{Milesi:2020esq}.
The classifier output is denoted by $\mathcal{P}_e$.
We require the signal-side electron to satisfy $\mathcal{P}_e > \PIDThre$, which yields an efficiency of $\ePIDEff$ and a pion-misidentification rate of $\ePIDFake$.

After reconstructing the $\eta$ candidate,
the momenta of the identified electrons are corrected for bremsstrahlung by including photons with $E > \EThreBrem~\mathrm{MeV}$ that are not used in the $\eta$ reconstruction and are within a cone of $\bremRadian$ radians around the electron direction.

No PID requirement is imposed on the tag-side track; however, the track is tagged as a lepton if it satisfies either $\mathcal{P}_e > \tagPIDThre$ or $\mathcal{P}_\mu > \tagPIDThre$,
and as a hadron otherwise.
This PID-based classification is used only to categorize the tag side and is not used to reject events.
Therefore, the tag-side track may be either a charged hadron or a lepton.
No PID requirement is imposed on the two charged tracks used as pion candidates for the reconstruction of the $\eta \to \pi^+ \pi^- \pi^0$ decay.

We perform four independent searches for the
$\tau^- \to e^- \eta(\to \gamma\gamma)$,
$\tau^- \to e^- \eta(\to \pi^+\pi^-\pi^0)$,
$\tau^- \to \mu^- \eta(\to \gamma\gamma)$,
and $\tau^- \to \mu^- \eta(\to \pi^+\pi^-\pi^0)$ decay modes.
The differences in final-state topologies between the $\eta$ decay channels and lepton flavors lead to distinct reconstruction and selection conditions.
For the signal MC sample, truth matching is performed by comparing the final-state particles of each reconstructed signal candidate with the corresponding generated particles in the MC decay history.
The signal efficiency is determined using candidates that satisfy this truth-matching requirement.
Cross-feed between channels is explicitly verified to be negligible in simulated events after the full event selection.

The searches are carried out in a two-dimensional plane defined by
the reconstructed $\tau^-$ mass ($M$), $M^2= (p_\ell + p_\eta)^2$, and the energy difference
$\Delta E = E_\tau^{\mathrm{CM}} - \sqrt{s}/2$,
where $p_\ell$ and $p_\eta$ denote the reconstructed four-momenta
of the signal-side lepton and $\eta$ candidate, respectively,
and $E_\ell^{\mathrm{CM}}$ and $E_\eta^{\mathrm{CM}}$ are their corresponding
energies evaluated in the CM frame,
with $E_\tau^{\mathrm{CM}} = E_\ell^{\mathrm{CM}} + E_\eta^{\mathrm{CM}}$.
The $\tau^-$ decay vertex is reconstructed using TreeFit~\cite{Krohn:2019dlq},
which performs a kinematic fit to the full decay chain with mass constraints on the reconstructed $\pi^0$ and $\eta$ candidates to improve the resolution of $M$.

\section{Analysis Region Definition}
In contrast to SM tau decays, the signal decay does not involve neutrinos. Thus, signal events peak at $M \simeq 1.777~\mathrm{GeV}/c^{2}$ and $\Delta E \simeq 0$.
To define the analysis regions, the simulated signal distributions in $M$ and $\Delta E$ are fitted with asymmetric Crystal Ball functions implemented in the RooFit framework~\cite{Verkerke:2003ir}.
Only the Gaussian-core width parameters obtained from these fits are used for this purpose;
they are denoted by $\delta^{M}_{L}$, $\delta^{M}_{R}$, $\delta^{\Delta E}_{L}$, and $\delta^{\Delta E}_{R}$, where $L$ ($R$) denotes the lower (upper) side of the $M$ and $\Delta E$ distributions.
Table~\ref{table:table_region_pars} summarizes the width parameters together with the correlation angle between $M$ and $\Delta E$ for all channels.
The correlation angle is determined from the slope of a local linear fit to the $M$ versus $\Delta E$ profile of signal MC events around the signal peak, where the profile is well approximated by a straight line.
This fit is used only to determine the orientation of the signal regions.
For simplicity, these parameters are collectively denoted as $\delta$.
All distances in the $M-\Delta E$ plane are expressed in units of the Gaussian widths $\delta$.

\begin{figure*}[t]
	\centering
	\includegraphics[width=0.96\textwidth]{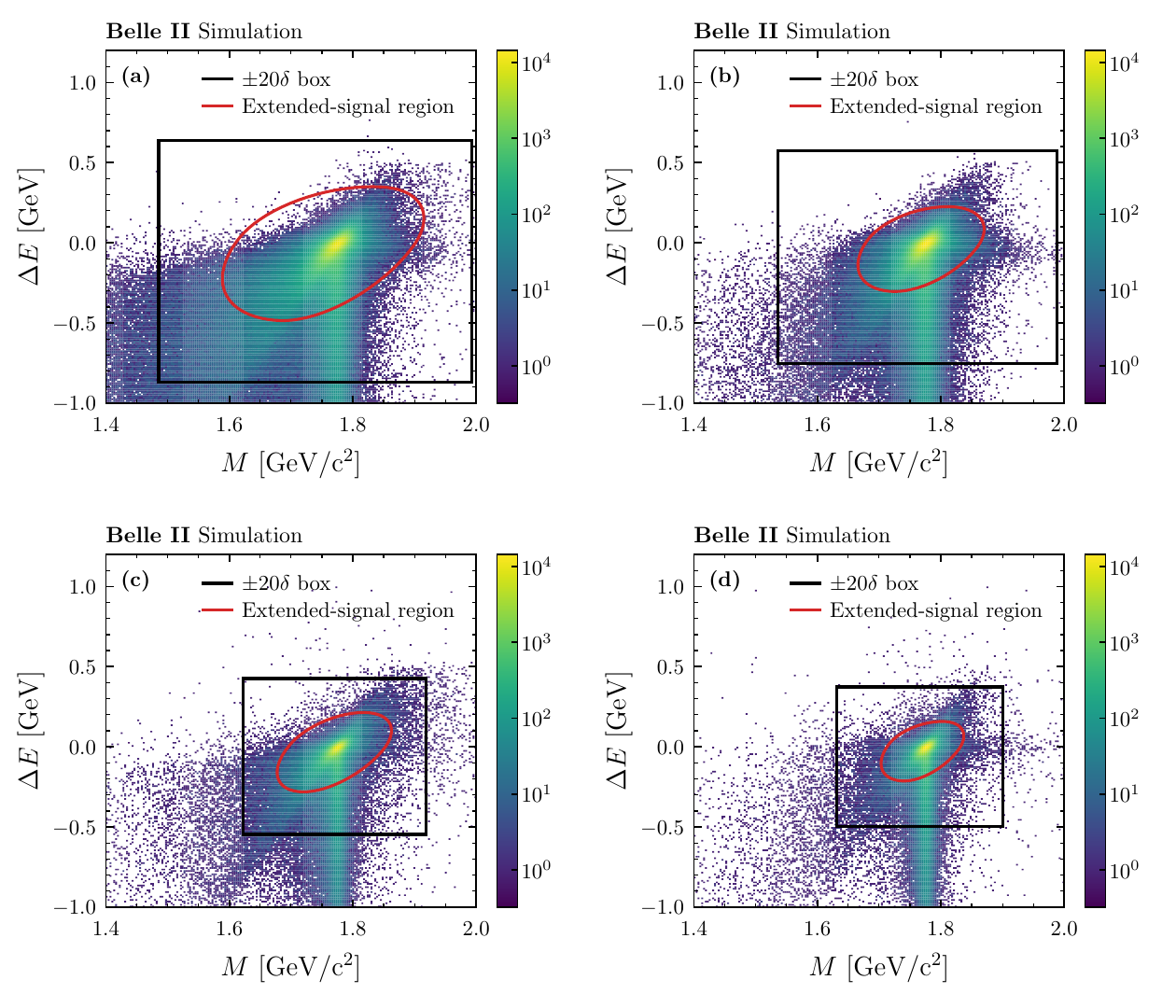}
	\caption{Distributions of signal MC events in the two-dimensional plane $(M, \Delta E)$ after reconstruction for: $\tau^-\to e^- \eta(\to\gamma\gamma)$ (top left), $\tau^-\to \mu^- \eta(\to\gamma\gamma)$ (top right),
		 $\tau^-\to e^- \eta(\to\pi^+\pi^-\pi^0)$ (bottom left), $\tau^-\to \mu^- \eta(\to\pi^+\pi^-\pi^0)$ (bottom right).
		The region enclosed by the red solid-line indicates the extended-signal region used in the analysis, while the black box represents the $\pm20\delta$ region. The region inside the black box but outside the red ellipse constitutes the sideband.
		The plots are shown with a logarithmic scale on the $z$ axis.
		\label{fig:fig_SR}}
\end{figure*}

Several regions are defined in the $(M,\,\Delta E)$ plane for signal extraction and background estimation: the signal region (SR), the extended-signal region, the sideband region (SB), and the outer $\pm20\delta$ box.
The $\pm20\delta$ box defines the outer boundary of the analysis region and excludes events far from the signal peak.
The size of the SR is determined through a figure-of-merit (FOM) optimization using an asymmetric ellipse in the $(M,\,\Delta E)$ plane.
The half-axes of the ellipse are defined by the corresponding $\delta$ values, and its rotation angle is determined by the correlation between $M$ and $\Delta E$.
Figure~\ref{fig:fig_SR} shows the signal distributions for the four channels in the $(M,\,\Delta E)$ plane after reconstruction.
The extended-signal region is defined using the same asymmetric ellipse, chosen to contain 90\% of the signal probability density.
To avoid analysis bias, the data in this region were not inspected until all event-selection criteria and background-estimation procedures were finalized.
The SB corresponds to the area between the extended-signal region and the $\pm20\delta$ box.
Assuming a branching fraction equal to the observed upper limit, the expected signal leakage into the sideband is negligible compared with the statistical uncertainty in the background estimate, supporting the use of the sideband for background estimation.

\begin{table*}[t]
	\centering
	\caption{Width parameters $\delta$ and correlation angle for $M$ and $\Delta E$. \label{table:table_region_pars}}
	\begin{tabular}{l c c c c}
	\hline\hline
	& $e^-\eta(\to\gamma\gamma)$ & $\mu^-\eta(\to\gamma\gamma)$ & $e^-\eta(\to\pi^+\pi^-\pi^0)$ & $\mu^-\eta(\to\pi^+\pi^-\pi^0)$ \\
	\hline
	$\delta_L^M~(\mathrm{MeV/c^2})$ & $14.49\pm0.08$ & $10.86\pm0.06$ & $\phantom{2}7.66\pm0.09$ & $\phantom{2}7.29\pm0.04$ \\
	$\delta_R^M~(\mathrm{MeV/c^2})$ & $11.96\pm0.06$ & $10.60\pm0.05$ & $\phantom{2}7.17\pm0.06$ & $\phantom{2}6.18\pm0.04$ \\
	$\delta_L^{\Delta E}~(\mathrm{MeV})$ & $42.95\pm0.65$ & $32.25\pm0.40$ & $27.02\pm0.43$ & $24.56\pm0.25$ \\
	$\delta_R^{\Delta E}~(\mathrm{MeV})$ & $37.45\pm0.36$ & $28.83\pm0.25$ & $21.58\pm0.25$ & $18.81\pm0.20$ \\
	$\rho$ & $-11.28^\circ$ & $-10.46^\circ$ & $-12.26^\circ$ & $-10.47^\circ$ \\
	\hline\hline
	\end{tabular}
\end{table*}

\section{Background Suppression and Estimation}
After the reconstruction stage, further background suppression is required to improve the sensitivity of the analysis.

In the electron channels, Bhabha events constitute the dominant background component.
This background is suppressed in a first step using simple kinematic requirements on:
(i) the maximum opening angle between tracks in the CM frame,
$\theta_{\mathrm{maximum}}^{\mathrm{CM}} < \maxOpenAngle^{\circ}$;
(ii) the total energy deposited in the ECL,
$E_{\mathrm{total}}^{\mathrm{ECL}} < \ECLEnergy~\mathrm{GeV}$;
and (iii) the sum of ECL energies associated with all charged tracks,
$E_{\mathrm{tracks}}^{\mathrm{ECL}} < \ECLTrackEnergy~\mathrm{GeV}$.
These requirements are effective at suppressing non-radiative Bhabha events.
No corresponding Bhabha suppression is applied in the muon channels.

Further background suppression is optimized separately for the two $\eta$ decay modes.
For the $\eta \to \gamma\gamma$ channels, the background level remains higher,
and both a cut-based selection and a multivariate classifier are employed.
For the $\eta \to \pi^+ \pi^- \pi^0$ channels, the background levels are lower,
and a cut-based selection alone provides sufficient background suppression.

The expected number of background events in the signal region, $N_{\mathrm{exp}}^{\mathrm{bkg}}$, which is needed to compute the branching fraction and the upper limit, is estimated using data-driven methods.
However, after background suppression, the remaining background shapes in $M$ and $\Delta E$ differ significantly across channels
due to the use of different background suppression criteria.
Therefore, different background estimation methods are employed for the two decay modes.
For the $\eta \to \gamma\gamma$ mode, a counting-based method is applied using two variables that are approximately uncorrelated for background.
In contrast, for the $\eta \to \pi^+ \pi^- \pi^0$ mode, no such pair of uncorrelated variables is available, and a specific background shape is observed in the sideband regions.
Therefore, a two-dimensional unbinned maximum-likelihood fit is performed in the $(M,\,\Delta E)$ plane.

\subsection{$\eta \to \gamma\gamma$ Channels}
The background suppression and estimation procedures for the $\eta \to \gamma\gamma$ channels are described below.

\subsubsection{Background Suppression}

The cut-based selection is designed to suppress backgrounds from low-multiplicity events such as radiative Bhabha ($e^+e^-\gamma$), dimuon ($\mu^+\mu^-(\gamma)$), and $\ell^+\ell^-\ell^{\prime+}\ell^{\prime-}$.
The $\eta$ candidate mass is required to satisfy $\etaMLowG < M_{\eta} < \etaMHighG~\mathrm{MeV}/c^{2}$,
which corresponds to a mass window of $-2\sigma$ to $+1.5\sigma$, where $\sigma$ is the resolution.
We require $\thrustLowEG$ ($\thrustLowMG$) $< T < \thrustHighG$ and
$\missAngleLow < \theta_{\mathrm{miss}} < \missAngleHigh~\mathrm{rad}$ for the electron (muon) channel, where $\theta_{\mathrm{miss}}$ is the polar angle of the missing momentum in the laboratory frame.
The number of photons on the signal side is required to be either $\nGammaSigLowG$ or $\nGammaSigHighG$, including the photons from the $\eta$ decay.
The cosine of the angle between the CM momenta of the lepton and the $\eta$ is required to satisfy $\cosEtaLeptonLow < \cos\theta_{\ell\eta}^{\mathrm{CM}} < \cosEtaLeptonHigh$.
The energy of the tag-side track in the CM frame, divided by $\sqrt{s}$, is limited to values below $\tagMomentumEG$ ($\tagMomentumMG$) for the electron (muon) channel.
The momentum of the $\eta$ meson in the lab frame is required to be greater than $\etaMomentumEG~\mathrm{GeV}/c$ and $\etaMomentumMG~\mathrm{GeV}/c$ for the electron and muon channels, respectively.

To further suppress Bhabha events in the forward and backward regions in the electron channel, an additional requirement is imposed, $|\cos\theta_{\eta}^{\mathrm{CM}}| < \etaCosEG$.
In the muon channel, two additional requirements are imposed to suppress residual backgrounds
and to improve the data--MC agreement in the sideband regions:
(i) the visible energy in the CM frame must be smaller than $\sqrt{s}$, and
(ii) the number of photons on the tag-side hemisphere is required to be less than $\nGammaTagMG$.
These additional cuts are not applied in the electron channel,
where the background composition is dominated by Bhabha events
that are already suppressed by dedicated selection criteria.

The simulated yields are scaled to the data luminosity and corrected for PID efficiency differences between data and simulation.
After these corrections, the selection removes $\relBkgSuppRateEG$ ($\relBkgSuppRateMG$) of background events
while retaining a signal efficiency of $\absSigEffEG$ ($\absSigEffMG$) in the $\pm20\delta$ box for the electron (muon) channel.
The simulated background in the electron channel contains about $\nBkgEG$ events inside the $\pm20\delta$ box, primarily from $\tau^+ \tau^-$, $q\bar{q}$, and radiative $e^+e^-\gamma$ processes,
while in the muon channel there are about $\nBkgMG$ events inside the $\pm20\delta$ box, including $\tau^+ \tau^-$, $q\bar{q}$, and a small contribution from $\mu^+ \mu^- (\gamma)$.

Further background suppression is performed using a gradient boosted decision tree (GBDT) classifier~\cite{Friedman:2001wbq,Chen:2016btl}.
The optimal SR size and $q_{\mathrm{BDT}}$ threshold are determined by maximizing the Punzi FOM~\cite{Punzi:2003bu}, defined as
\begin{equation}
	FOM = \frac{\epsilon_{\mathrm{sig}}}{a/2 + \sqrt{B}},
\end{equation}
where $\epsilon_{\mathrm{sig}}$ is the signal efficiency, and $B$ is the expected number of background events in the signal region estimated from Monte Carlo simulation and used exclusively for the optimization of the event selection. The parameter $a = 1.28$ corresponds to a 90\% confidence level.
The size of the SR and the threshold on the GBDT output $q_{\mathrm{BDT}}$ are optimized simultaneously using the validation samples.

A total of 17 input variables are used in the GBDT. Event-level variables include the second Fox-Wolfram moment ratio ($R_2$),
the magnitude of the missing momentum in the CM frame, the missing mass squared of the event,
and the cosine of the angle between the missing momentum and each of the following directions in the CM frame:
(i) the thrust axis, (ii) the lepton momentum, and (iii) the tag-side track momentum.
Signal-side variables include the number of photons in the signal-side hemisphere; the lepton and $\eta$ polar angles;
the cosine of the angle between the lepton and the $\eta$ meson; the energy of the $\eta$ meson normalized by $\sqrt{s}$;
the energy of the less energetic photon from the $\eta$ decay; and the opening angle between the two photons from the $\eta$ decay,
all defined in the CM frame, as well as the $\tau^-$ flight-length significance, defined as $L_\tau/\sigma_{L_\tau}$ in the laboratory frame.
Here, $L_{\tau}$ is the reconstructed distance between the interaction point and the $\tau^-$ decay vertex, projected along the $\tau^-$ momentum, and $\sigma_{L_{\tau}}$ is the corresponding uncertainty.
Tag-side variables include the number of photons in the tag-side hemisphere,
the total photon energy in the tag-side hemisphere evaluated in the CM frame,
and a particle identification flag indicating whether the tag-side track is identified as a lepton or a hadron based on PID information.

We use a $k$-fold cross-validation procedure~\cite{10.1145/307400.307439} with $k=4$ to address the limited size of the simulated samples.
The signal and background MC samples are first split into two equal subsamples: one used for training and validation in the $k$-fold procedure,
and the other used as an independent test sample. In the $k$-fold procedure,
the first subsample is divided into 4 folds, and each classifier is trained using $k-1$ folds and validated on the remaining fold.
The validation folds are used to optimize the GBDT classifier and the event selection, while the test sample is used only to evaluate the expected yields.
For events in the test sample, the final GBDT response is taken as the average of the outputs from the $k$ classifiers.

\begin{figure}[t]
\centering
\includegraphics[width=\columnwidth]{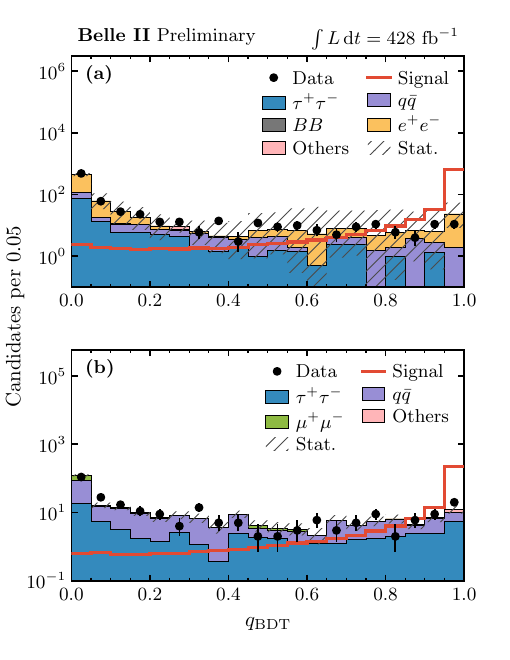}
\caption{Distribution of the GBDT output ($q_{\mathrm{BDT}}$) for $\tau^- \to \ell^- \eta(\to \gamma\gamma)$ in the sideband regions.
	The signal distribution is overlaid without any region selection.
	Black points represent data, while the red histogram represents the signal MC with arbitrary normalization.
	The colored histograms indicate the background MC contributions.
	Panels (a) and (b) correspond to the electron and muon channels, respectively.
	\label{fig:fig_pbdt}}
\end{figure}

To improve the performance of the classifier, additional background samples with simulated beam-backgrounds are incorporated in the training process.
These include $\bdtRIttqq~\mathrm{ab^{-1}}$ of simulated $\tau^+ \tau^-$ and $q\bar{q}$ events,
$\bdtRIee~\mathrm{fb^{-1}}$ of $e^+e^-$ events, and $\bdtRImm~\mathrm{ab^{-1}}$ of $\mu^+ \mu^-$ events.
These additional samples are used solely for training and are not included in the optimization or yield extraction steps.
The distributions of the GBDT output $q_{\mathrm{BDT}}$ for both signal and background in the electron and muon channels are shown in Fig.~\ref{fig:fig_pbdt}.
For the electron channel, the Bhabha background has a limited effective sample size because it is dominated by a small number of high-weight events.
We therefore train 100 classifiers with different random seeds and use the average classifier output as the nominal Bhabha prediction.
The RMS of the outputs is assigned as the uncertainty associated with the variation in training.
This ensemble procedure is applied only to the electron channel, in which the Bhabha background is sizable.

\begin{figure*}[t]
\centering
\includegraphics[width=\textwidth]{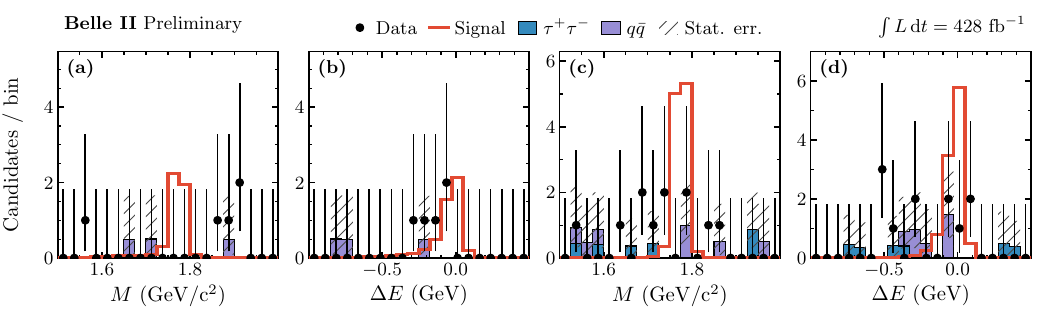}
\caption{
			Distributions of $M$ (a, c) and $\Delta E$ (b, d) for $\tau^- \to e^- \eta(\to \gamma\gamma)$ and $\tau^- \to \mu^- \eta(\to \gamma\gamma)$, respectively, for candidates in the sideband regions after the final selection.
			The background MC contributions are shown as stacked filled histograms,
			  the hatched areas indicate the statistical uncertainty. The signal distribution, overlaid without applying any region selection, is shown as red histograms with arbitrary normalization. Data are displayed as black dots with error bars.
			\label{fig:fig_gammach_mde}}
\end{figure*}

The optimized SR sizes are $\SREG~\delta$ and $\SRMG~\delta$, while the threshold on $q_{\mathrm{BDT}}$ is $\SRPBDT$, both for the electron and muon channels, respectively.
Application of the GBDT classifier further suppresses backgrounds by $\bdtRelBkgSuppRateEG$ and $\bdtRelBkgSuppRateMG$ in the electron and muon channels, respectively.
The GBDT efficiency is 78.1 (74.9)\% for the electron (muon) channel.
The final signal efficiencies in the optimized SR for $\tau^- \to e^- \eta(\to \gamma\gamma)$ and $\tau^- \to \mu^- \eta(\to \gamma\gamma)$ are $\bdtSRAbsSigEffEG$ and $\bdtSRAbsSigEffMG$, respectively.
The $M$ and $\Delta E$ distributions after the final selection are shown Fig.~\ref{fig:fig_gammach_mde} for the $\eta \to \gamma\gamma$ decay modes.

\subsubsection{Background Estimation}
For the $\eta\to\gamma\gamma$ mode, the background yield in the SR is estimated using a data-driven counting method based on the two-dimensional sideband regions in the $M$--$\Delta E$ plane.
This approach avoids relying on a parametric model for the background shape that is not sufficiently constrained for this channel.
Two variables, $q_{\mathrm{BDT}}$ and $\delta$, which are approximately uncorrelated for background and exhibit nearly flat distributions, are used to estimate the background yield.
Under this assumption, the background contribution in the signal region can be inferred from event counts in control regions via a simple factorization relation.

\begin{figure*}[t]
\centering
\includegraphics[width=\textwidth]{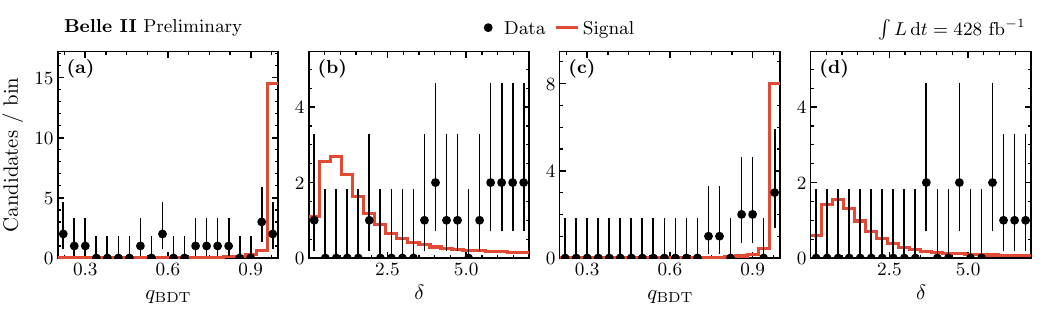}
\caption{Distributions of $q_\mathrm{BDT}$ (a, c) and $\delta$ (b, d) used in the data-driven background estimation method.
		Panels (a, b) correspond to the electron channel and panels (c, d) to the muon channel. In each case the D region is excluded.
		The signal distributions are overlaid without any region selection.
		The data are shown as black dots with error bars,
		and the signal MC is displayed as red histograms with arbitrary normalization.
		\label{fig:fig_abcd}}
\end{figure*}

To ensure smooth distributions suitable for this approach, we apply an additional requirement of $q_{\mathrm{BDT}} > \ABCDpBDTCut$ and $\delta < \ABCDDeltaCut$ to suppress background contributions that exhibit peaking structures in the $(q_{\mathrm{BDT}},\delta)$ plane.
Based on these two variables, four regions (A, B, C, and D) are defined.
Region A is defined as the sideband region with low $q_{\mathrm{BDT}}$ ($< \SRPBDT$) and large $\delta$ ($> \BREG$ for electrons, $> \BRMG$ for muons). This region  corresponds to events outside both the signal and extended-signal regions while satisfying the additional requirement.
Region B shares the same $q_{\mathrm{BDT}}$ requirement as region A, but lies within the signal-like $\delta$ region ($< \SREG$ for electrons, $< \SRMG$ for muons), capturing events with background-like classifier output but signal-like kinematics.
Region C is defined by high $q_{\mathrm{BDT}}$ ($> \SRPBDT$) and large $\delta$ (as defined for region A), representing events with signal-like classifier scores but lying outside the kinematic region of interest.
Region D corresponds to the signal region and satisfies $q_{\mathrm{BDT}} > \SRPBDT$ and $\delta < \SREG$ for electrons ($< \SRMG$ for muons).
The distribution of $q_{\mathrm{BDT}}$ and $\delta$ in the combined A, B, and C regions is shown in Fig.~\ref{fig:fig_abcd}.
No significant structure is observed in these distributions.
The expected yield in region D can be given by
\begin{equation}
	N_{\mathrm{exp}}^{\mathrm{bkg}} = N_D = \frac{N_B}{N_A} \times N_C
\end{equation}
The numbers of observed events are $N_A = \nAE$ ($\nAM$), $N_B = \nBE$ ($\nBM$), and $N_C = \nCE$ ($\nCM$) for the electron (muon) channel.
Due to the small sample, we employ parameterized (toy) MC simulations to estimate both $N_{\mathrm{exp}}^{\mathrm{bkg}}$ and its uncertainty.
In each toy trial, the observed event counts in the sideband regions ($N_A$, $N_B$, and $N_C$) are modeled by Gamma distributions, which are the continuous analogues of Poisson distributions.
This treatment avoids singular behavior in the background estimate when zero event counts are observed.
The resulting background estimates are $\nExpNomEG^{\nExpErrUpEG}_{\nExpErrDnEG}$ and $\nExpNomMG^{\nExpErrUpMG}_{\nExpErrDnMG}$ for the electron and muon channels, respectively.

\subsection{$\eta\to\pi^+\pi^-\pi^0$ Channels}
The  background suppression and estimation procedures for the $\eta \to \pi^+\pi^-\pi^0$ channels are described below.

\subsubsection{Background Suppression}
Since the background contamination is smaller than in the $\eta \to \gamma\gamma$ mode, looser cuts are applied. The size of the SR is then optimized to maximize the Punzi FOM.
The $\eta$ mass is required to satisfy $\etaMLowP < M_{\eta} < \etaMHighP~\mathrm{MeV}/c^{2}$, corresponding to a $\pm5\sigma$ mass window.
The $\pi^0$ mass is required to lie within $\piMLowP < M_{\pi^0} < \piMHighP~\mathrm{MeV}/c^{2}$.
The polar angle of the missing momentum is required to satisfy the same condition as in the $\eta \to \gamma\gamma$ channel.
For both channels, 
the thrust value is required to lie within the range $\thrustLowP < T < \thrustHighP$,
the cosine of the angle between the lepton and the $\eta$ meson in the CM frame is required to be less than $0.82$, and the magnitude of the missing momentum must exceed $\missPLowP~\mathrm{GeV}/c$.
The photon multiplicity on the signal side is required to be less than $\nGammaSigHighP$ for the electron channel,
and to lie within the range $\nGammaSigLowMP < N_\gamma^{\mathrm{sig}} < \nGammaSigHighP$ for the muon channel.
For both channels, the number of tag-side photons must be smaller than $\nGammaTagHighP$.
We use a BDT originally developed to suppress fake clusters caused by limitations in the clustering algorithm~\cite{Cheema:2024iek}.
Its output score, denoted by $\mathcal{P}_{\mathrm{not,fake}}^{\gamma}$, is found to be effective in reducing background.
In the electron channel, we require the score of the lower-energy photon from the $\pi^0 \to \gamma\gamma$ decay to exceed $\fakePhotonSuppEP$. 
In the muon channel, the score of the higher-energy photon is required to exceed $\fakePhotonSuppMP$.
To further suppress high-energy, low-multiplicity background events in the electron channel, we require $E_e^{\mathrm{CM}}/\sqrt{s} < \EeEP$.
The above selections suppress background by $\relBkgSuppRateEP$ ($\relBkgSuppRateMP$) while retaining a signal efficiency of $\absSigEffEP$ ($\absSigEffMP$) in the $\pm20\delta$ box for the electron (muon) channel.
The remaining simulated background events in both channels are dominated by $\tau^+ \tau^-$ and $q\bar{q}$ processes.

\begin{figure*}[t]
\centering
\includegraphics[width=\textwidth]{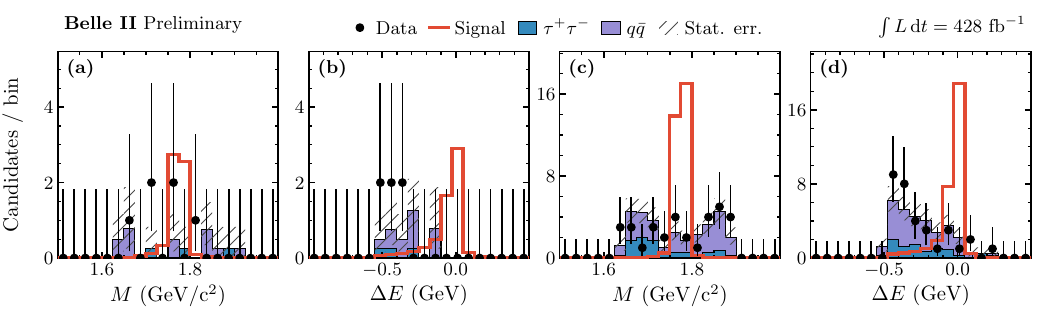}
\caption{Distributions of $M$ (a, c) and $\Delta E$ (b, d) for $\tau^- \to \ell^- (e^-, \mu^-) \eta(\to \pi^+\pi^-\pi^0)$
		with all selections applied in the sideband regions.
		The data are shown as black dots with error bars,
		and the signal MC is displayed as red histograms with arbitrary normalization.
		Background MC samples are shown as stacked filled histograms,
		and the signal distributions are overlaid without any region selection.
		The hatched areas indicate the statistical uncertainties of the background MC.
		\label{fig:fig_2pic_mde}}
\end{figure*}

The sizes of the SRs are optimized separately for the electron and muon channels by maximizing the Punzi FOM.
The optimized SR sizes are $\SREP~\delta$ and $\SRMP~\delta$ for the electron and muon channels, respectively.
The resulting signal efficiencies within the SR are $\SRAbsSigEffEP$ for $\tau^- \to e^- \eta(\to \pi^+ \pi^- \pi^0)$ and $\SRAbsSigEffMP$ for $\tau^- \to \mu^- \eta(\to \pi^+ \pi^- \pi^0)$.
Figure~\ref{fig:fig_2pic_mde} shows the distributions of $M$ and $\Delta E$ for the $\eta \to \pi^+ \pi^- \pi^0$ decay mode after background suppression, for the electron and muon channels.
Both the data and background MC yields decrease as $\Delta E$ increases.

\subsubsection{Background Estimation}
For the $\eta \to \pi^+ \pi^- \pi^0$ channel, we perform a two-dimensional unbinned fit in $(M, \Delta E)$.
The $M$ distribution is modeled with a constant function, as it exhibits no significant structure, while the $\Delta E$ distribution is described by an exponential function.

For convenience, we define rectangular boxes enclosing the rotated elliptical signal and extended-signal regions, referred to as the SR box and the extended-signal region box, respectively.
The fit is performed using events inside the previously defined $\pm20\delta$ box but outside the extended-signal region box.
The background yield in the SR box, $N_{\mathrm{exp}}^{\mathrm{bkg,box}}$, is obtained by integrating the fit function over the box.
This yield is then scaled by the ratio of the SR ellipse area to that of the enclosing box to obtain the expected yield in the SR, $N_{\mathrm{exp}}^{\mathrm{bkg}}$.

\begin{figure}[t]
\centering
\includegraphics[width=\columnwidth]{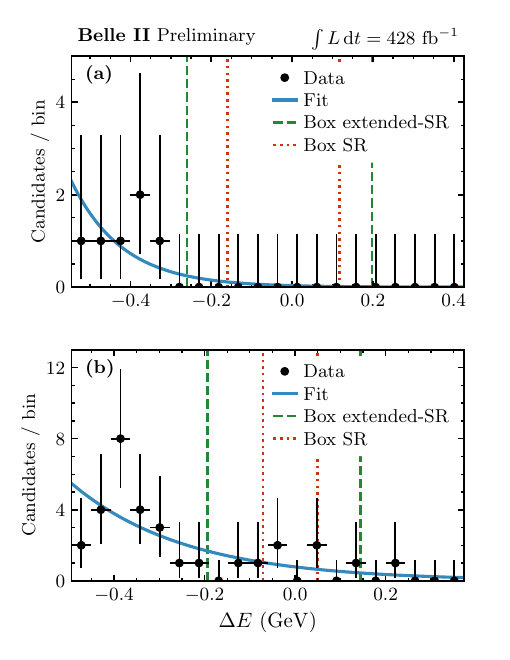}
\caption{Fits to the $\Delta E$ distributions in the $e^-$ (a) and $\mu^-$ (b) channels for $\eta\to\pi^+\pi^-\pi^0$.
			The data from outside the extended-signal region box are shown as black dots with error bars.
			The blue line represents the fit function.
			The green dashed and red dotted vertical lines show the $\Delta E$ boundaries of the extended-signal region box (Box extended-SR) and signal region box (Box SR), respectively.
		\label{fig:fig_fit}}
\end{figure}

The dependence of the area ratio between the SR ellipse and the enclosing box on the exponential slope is studied using toy MC simulations.
The final estimates are $N_{\mathrm{exp}}^{\mathrm{bkg}} = \nExpNomEP^{\nExpErrUpEP}_{\nExpErrDnEP}$ and $\nExpNomMP^{\nExpErrUpMP}_{\nExpErrDnMP}$ for the electron and muon channels, respectively.
The quoted uncertainties are the statistical uncertainties obtained from the fits.
The fits to the data are shown in Fig.~\ref{fig:fig_fit}.
Toy MC generated from the fitted functions show that the median fitted background yield is consistent with the nominal fit result.
No fit bias is therefore observed for the background-yield estimation.
\section{Systematic Uncertainties}
The measured branching fraction $\mathcal{B}(\tau^- \to \ell^- \eta)$ depends on the signal efficiency, the
$e^+e^- \to \tau^+\tau^-$ cross section, the expected number of background events in the SR, and the integrated luminosity.
Systematic uncertainties associated with these inputs are therefore propagated into the branching fraction measurement.
Sources of systematic uncertainty on the signal efficiency include PID, tracking, trigger efficiency, $\eta$ reconstruction, the GBDT selection, and the presence of fake signal candidates (defined below).
In addition, uncertainties related to $N_{\mathrm{exp}}^{\mathrm{bkg}}$ arise from the photon energy scale, the track momentum scale, and external inputs such as branching fractions, the $\tau$-pair cross section, and the integrated luminosity.
The evaluation procedures for each source are described below.

The PID efficiency is studied using control samples with clean lepton signatures.
Correction factors to account for data--MC discrepancies are derived from $J/\psi \to e^+e^-$, $J/\psi \to \mu^+\mu^-$, $e^+e^- \to e^+e^-e^+e^-$, and $e^+e^- \to e^+e^-\mu^+\mu^-$ samples.
For each mode, these corrections are applied to the MC, the resulting signal yields are re-evaluated after changing the correction factors by $\pm1\sigma$ and finally the observed variations are taken as the systematic uncertainty from PID.

Tracking uncertainties are evaluated with the tag-and-probe technique using $e^+e^- \to \tau^+\tau^-$ events.
In this method, three tracks are reconstructed and used as the tag, while the reconstruction efficiency of the probe track is measured in data and compared with MC.
The data-to-MC efficiency ratio is consistent with unity; its uncertainty of $\relTrackingErr\%$ per track is assigned as the systematic uncertainty.
Because the $\eta \to \gamma\gamma$ and $\eta \to \pi^+\pi^-\pi^0$ channels involve different numbers of charged tracks, the corresponding tracking-related uncertainties are $\relTrackingErrG\%$ and $\relTrackingErrP\%$, respectively.

Trigger-related uncertainties are evaluated using $\tau^+\tau^-$ control samples with topologies resembling the signal modes.
For $\eta \to \gamma\gamma$, we use $1\times1$-prong decays with $\tau^- \to \pi^- \pi^0(\to \gamma\gamma)\nu_\tau$,
while for $\eta \to \pi^+\pi^-\pi^0$, we use $3\times1$-prong decays with $\tau^- \to \pi^- \pi^+ \pi^- \pi^0(\to \gamma\gamma)\nu_\tau$.
These modes are chosen because their final states contain the same numbers of photons and charged tracks as the signal, except for the presence of a neutrino.
The trigger efficiency is measured using a method based on orthogonal trigger categories,
and the uncertainty is assigned based on the data--MC differences after accounting for a possible bias in the method.
The trigger uncertainties are found to range from $\relTrgErrEP\%$ to $\relTrgErrMG\%$ depending on the lepton flavor and $\eta$ decay mode.

The difference in the photon reconstruction efficiency between data and simulation is quantified by a correction factor for each photon.
The correction factor is obtained from radiative dimuon events, $e^+e^- \to \mu^+\mu^-\gamma$, using the photon energy inferred from the dimuon recoil.
To evaluate the associated systematic uncertainty, the product of the correction factors for the two photons is applied as an event weight to the signal MC sample.
The resulting relative change from the nominal signal yield is assigned as the systematic uncertainty.
The uncertainties are $\relEtaErrEG\%$ and $\relEtaErrMG\%$ for the electron and muon channels with $\eta\to\gamma\gamma$, respectively,
and $\relEtaErrEP\%$ and $\relEtaErrMP\%$ for the corresponding channels with $\eta\to\pi^+\pi^-\pi^0$, respectively.

To assess the systematic uncertainty arising from the mismodeling of the GBDT input variables,
i.e., discrepancies between the MC simulation and data, a control sample is used to compare the signal selection efficiencies between data and MC.
We apply the classifiers trained separately for each signal mode to the control sample $\tau^- \to K^- \eta(\to \gamma\gamma)\nu_\tau$.
We adjust the $q_{\mathrm{BDT}}$ thresholds such that the relative efficiencies for MC truth-matched decays in the control sample match those of the signal samples.
At these thresholds, we compare the total selection efficiencies between data and MC, defined inclusively in data and including both signal and background in MC.
The efficiency ratio is then used to derive the systematic uncertainty.
The resulting differences between data and MC are $\relBDTErrE\%$ and $\relBDTErrM\%$ for the electron and muon channels, respectively.

To check whether the small size of the Bhabha sample could introduce a bias in the classifier output, 
the GBDT is retrained multiple times with different random seeds while keeping the test and data samples fixed. 
The ensemble-averaged GBDT output distributions for the validation and test samples are compared with the corresponding distribution in data. 
No systematic bias is observed, and the variations among the retrainings are found to be consistent with the expected statistical fluctuations. 
Hence, the limited size of the Bhabha sample does not introduce any additional bias, and no further systematic uncertainty is assigned.

Fake signal candidates are defined as reconstructed candidates in the signal MC sample that do not satisfy the truth-matching requirement,
i.e., their final-state particles cannot be matched to the corresponding generated signal decay.
Such candidates arise from two sources:
(i) limitations of the truth-matching algorithm, and
(ii) multiple candidates reconstructed within a single event.
The second effect can also occur in generic background events and is suppressed
by the background rejection procedures.
Since these contributions cannot be disentangled in data,
the observed fraction of fake candidates in the signal MC
is assigned as a systematic uncertainty on the signal efficiency.
The GBDT selection strongly suppresses this contribution in the $\eta \to \gamma\gamma$ channel,
but small residual contributions remain in the $\eta \to \pi^+\pi^-\pi^0$ channel, corresponding to $\relFakeErrEP\%$ and $\relFakeErrMP\%$ for the electron and muon channels, respectively.

Systematic uncertainties on $N_{\mathrm{exp}}^{\mathrm{bkg}}$ are evaluated by varying the photon energy scale and track momentum scale by $\pm1\sigma$ and repeating the background estimation.
Since no change in $N_{\mathrm{exp}}^{\mathrm{bkg}}$ is observed, no additional systematic uncertainty is assigned to the background estimate.
The statistical uncertainty due to the finite size of the background-estimation samples is included separately through the gamma-constrained nuisance parameter in the limit calculation.

Additional uncertainties arise from external inputs: the branching fractions of $\eta \to \gamma\gamma$ and $\eta \to \pi^+\pi^-\pi^0$, taken to be 0.46\% and 1.09\%, respectively~\cite{ParticleDataGroup:2026mpi};
the $e^+e^- \to \tau^+\tau^-$ cross section of $0.919 \pm 0.003~\mathrm{nb}$, corresponding to a 0.33\% uncertainty~\cite{Banerjee:2007is,Banerjee:2021rtn};
and the integrated luminosity of $427.9 \pm 2.0~\mathrm{fb^{-1}}$, corresponding to a 0.47\% uncertainty~\cite{Belle-II:2024vuc}.

A summary of the relative systematic uncertainties in the expected signal yield is given in Table~\ref{table:table_sys_summary}.
Each contribution is treated as independent, and the total uncertainty is obtained by adding them in quadrature.
\begin{table*}[t]
	\renewcommand*{\arraystretch}{1.18}
	\centering
	\caption{Summary of relative systematic uncertainties in the expected signal yield for $\tau^{-}\to\ell^{-}\eta$, expressed in percent.
	The dashes indicate that no BDT selection is applied to the $\eta \to \pi^+\pi^-\pi^0$ channels.\label{table:table_sys_summary}}
	\begin{tabular}{ l c c c c}
		\hline
		\hline
		\multirow{2}{*}{Source}                          & \multicolumn{4}{c}{Uncertainty}$\left(\%\right)$                                           \\
		\cline{2-5}
		                                                 & $e^-\eta\left(\to\gamma\gamma\right)$            & $\mu^-\eta\left(\to\gamma\gamma\right)$ & $e^- \eta\left(\to \pi^{+}\pi^{-}\pi^{0}\right)$ & $\mu^-\eta\left(\to \pi^{+}\pi^{-}\pi^{0}\right)$ \\
		\hline
		PID                                              & $_{\relPIDErrDnEG}^{\relPIDErrUpEG}$             & $_{\relPIDErrDnMG}^{\relPIDErrUpMG}$    & $_{\relPIDErrDnEP}^{\relPIDErrUpEP}$             & $_{\relPIDErrDnMP}^{\relPIDErrUpMP}$              \\
		Trigger efficiency                               & $\relTrgErrEG$                                   & $\relTrgErrMG$                          & $\relTrgErrEP$                                   & $\relTrgErrMP$                                    \\
		Tracking efficiency                              & $\relTrackingErrG$                               & $\relTrackingErrG$                      & $\relTrackingErrP$                               & $\relTrackingErrP$                                \\
		Photon reconstruction efficiency                 & $\relEtaErrEG$                                    & $\relEtaErrMG$                           & $\relEtaErrEP$                                    & $\relEtaErrMP$                                     \\
		$\eta$ branching fraction & $0.46$                                           & $0.46$                                  & $1.09$                                           & $1.09$                                            \\
		BDT efficiency                                   & $\relBDTErrE$                                    & $\relBDTErrM$                           & --                                               & --                                                \\
		MC sample size                                   & $\relMCStatsErrEG$                               & $\relMCStatsErrMG$                      & $\relMCStatsErrEP$                               & $\relMCStatsErrMP$                                \\
		$\tau\tau$ cross section                         & $0.33$                                           & $0.33$                                  & $0.33$                                           & $0.33$                                            \\
		Fake signal                                      & $<0.01$                                          & $<0.01$                                 & $\relFakeErrEP$                                  & $\relFakeErrMP$                                   \\
		Luminosity                                       & $0.47$                                           & $0.47$                                  & $0.47$                                           & $0.47$                                            \\
		\hline
		\hline
	\end{tabular}
\end{table*}

\section{RESULTS}
\begin{figure*}[t]
	\centering
	\subfloat{\includegraphics[width=0.48\textwidth]{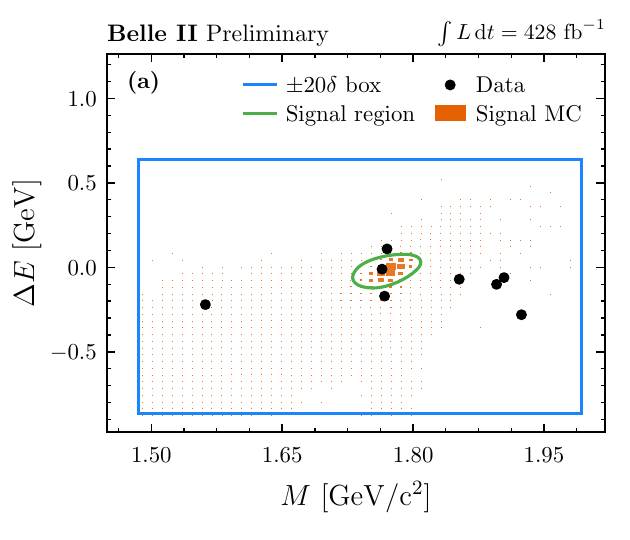}}
	\hfill
	\subfloat{\includegraphics[width=0.48\textwidth]{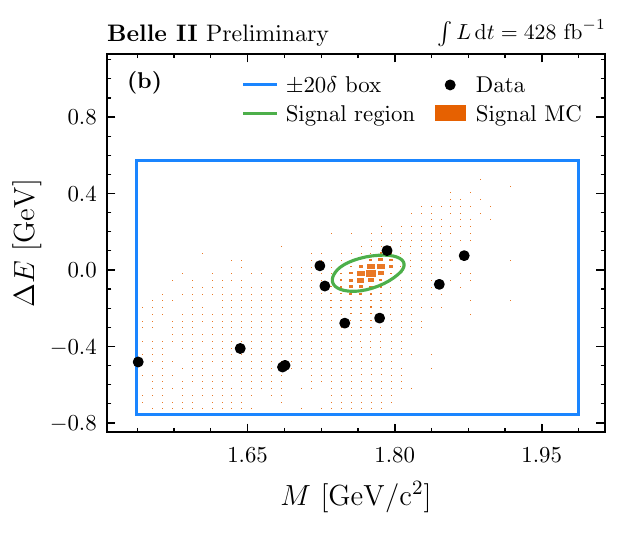}}
	\\
	\subfloat{\includegraphics[width=0.48\textwidth]{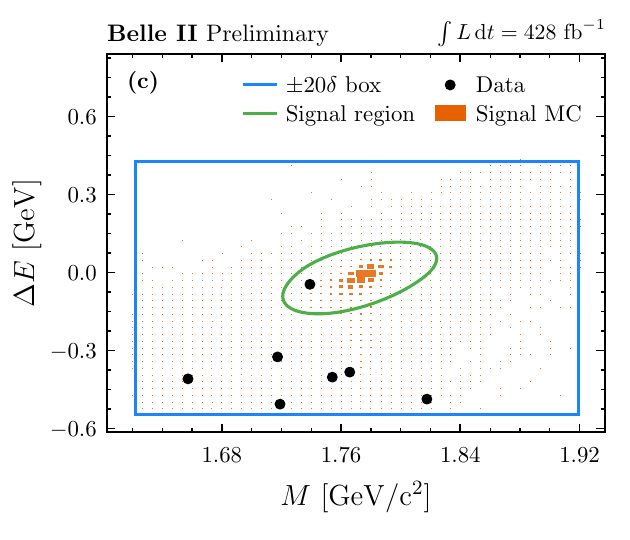}}
	\hfill
	\subfloat{\includegraphics[width=0.48\textwidth]{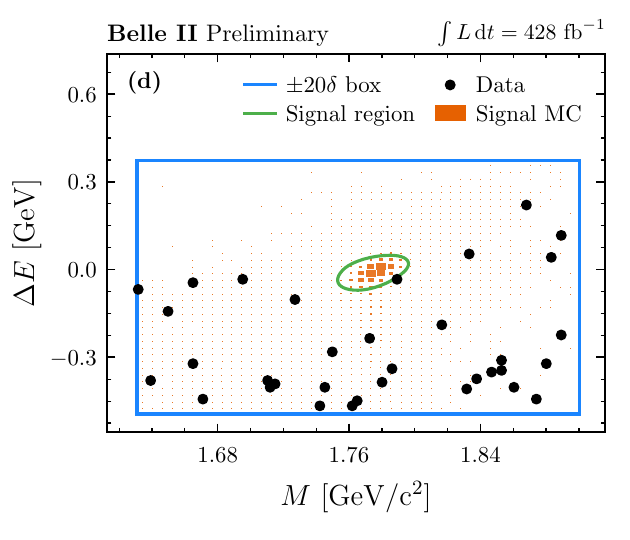}}
	\caption{Distributions of $\tau^- \to \ell^- \eta$ in the ($M,\Delta E$) plane:
			(a) $\tau^- \to e^- \eta(\to \gamma\gamma)$, (b) $\tau^- \to \mu^- \eta(\to \gamma\gamma)$,
			(c) $\tau^- \to e^- \eta(\to \pi^+\pi^-\pi^0)$, and (d) $\tau^- \to \mu^- \eta(\to \pi^+\pi^-\pi^0)$.
			The blue box shows the $\pm20\delta$ box, and the green ellipse represents the signal region.
			The signal MC is shown as a collection of filled orange boxes, where the signal density is proportional to the box size.
			Black dots indicate the data points.
		\label{fig:fig_2d_final}}
\end{figure*}

Figure~\ref{fig:fig_2d_final} shows the distributions of events in the $(M, \Delta E)$ plane after the full selection.
The observed numbers of events for each channel are $1$ ($\tau^-\to e^-\eta(\to\gamma\gamma)$), $0$ ($\tau^-\to \mu^-\eta(\to\gamma\gamma)$), $1$ ($\tau^-\to e^-\eta(\to\pi^+\pi^-\pi^0)$), and $0$ ($\tau^-\to \mu^-\eta(\to\pi^+\pi^-\pi^0)$).
The single event observed in the $\tau^- \to e^- \eta(\to \pi^+ \pi^- \pi^0)$ mode is less than $2\sigma$ above the background expectation.
The event counts are consistent with the expected background yields within uncertainties, and no significant excess or deficit is observed.
The branching fraction for $\tau^- \to \ell^- \eta$ is calculated as
\begin{equation}
	\mathcal{B}(\tau^- \to \ell^- \eta) = \frac{N_{\mathrm{obs}} - N_{\mathrm{exp}}^{\mathrm{bkg}}}{2L \times \sigma_{\tau\tau} \times \epsilon_{\mathrm{sig}}},
\end{equation}
where $N_{\mathrm{obs}}$ is the total number of events observed in the signal region,
and $N_{\mathrm{exp}}^{\mathrm{bkg}}$ is the expected number of background events, both summed over the two $\eta$ decay channels.
Here, $L$ is the integrated luminosity, $\sigma_{\tau\tau}$ is the cross section of $e^+e^- \to \tau^+ \tau^-$,
and $\epsilon_{\mathrm{sig}} = \sum_{i} \epsilon_i \times \mathcal{B}(\eta \to i)$ is the sum of signal efficiencies for the two $\eta$ decay modes,
each weighted by its branching fraction, with $i \in \{\gamma\gamma, \pi^+ \pi^- \pi^0\}$.
This expression assumes that there is no cross-feed between the two $\eta$ decay modes,
so that the quantities $N_{\mathrm{obs}}$, $N_{\mathrm{exp}}^{\mathrm{bkg}}$, and $\epsilon_{\mathrm{sig}}$ can be independently summed over the two channels.
Using the above equations we obtain:
$\mathcal{B}(\tau^- \to e^- \eta) = (3.85_{-3.14}^{+5.92}) \times 10^{-8}$ and
$\mathcal{B}(\tau^- \to \mu^- \eta) = (-1.34_{-1.75}^{+3.90}) \times 10^{-8}$.
The quoted uncertainties include statistical and systematic uncertainties added in quadrature.
The observed branching fractions are consistent with zero within these uncertainties;
therefore, no significant LFV signal is observed.  

To obtain the upper limits on the branching fractions, we use the modified frequentist $CL_s$ method~\cite{Junk:1999kv}, implemented in the \textsc{RooStats} framework~\cite{Moneta:2010pm}.
The test statistic is the one-sided profile likelihood ratio,
\begin{equation}
q_{\mu} =
\begin{cases}
-2\ln\lambda(\mu), & \hat{\mu} \leq \mu, \\
0, & \hat{\mu} > \mu,
\end{cases}
\qquad
\lambda(\mu)
=
\frac{
\mathcal{L}(\mu,\hat{\hat{\boldsymbol{\theta}}})
}{
\mathcal{L}(\hat{\mu},\hat{\boldsymbol{\theta}})
},
\end{equation}
where $\mu$ denotes the branching fraction being tested.
The quantities $\hat{\mu}$ and $\hat{\boldsymbol{\theta}}$ are the unconditional maximum likelihood estimators, while $\hat{\hat{\boldsymbol{\theta}}}$ denotes
the conditional maximum likelihood estimator for a fixed value of $\mu$.

The electron and muon modes are treated independently. For each lepton mode, the likelihood is constructed as the product of the likelihoods
for the two $\eta$ decay channels, $i\in{\gamma\gamma,\pi^+\pi^-\pi^0}$. Since no cross-feed is observed between the two $\eta$ decay channels, the likelihood
for each channel is written as
\begin{equation}
\mathcal{L}_{i}(\mu,\boldsymbol{\theta})
=\mathrm{Pois}\left(N_i\mid\mu s_i(\theta_{\epsilon,i}) + b_i\right)C_{\epsilon,i}(\theta_{\epsilon,i})C_{\mathrm{bkg},i}(b_i),
\end{equation}
where $N_i$ is the number of observed events,
$s_i=2L\sigma_{\tau\tau}\epsilon_i\mathcal{B}(\eta\to i)$ is the signal normalization for channel $i$, and $b_i$ is the expected background yield in the
signal region. The total likelihood for each lepton mode is
\begin{equation}
\mathcal{L}=\prod_i \mathcal{L}_i .
\end{equation}

Four nuisance parameters are used in each lepton-mode likelihood.
For each $\eta$ decay channel, the background yield is assigned one nuisance parameter constrained by a gamma term, with $N_{\mathrm{exp},i}^{\mathrm{bkg}}$ treated as an auxiliary observation.
The finite statistical precision of the background estimate is included through this constraint.
The signal efficiency is assigned one Gaussian-constrained nuisance parameter for each $\eta$ decay channel.
The relative uncertainty used in this constraint is obtained by adding the independent signal-efficiency systematic uncertainties in quadrature.

The scan is performed over 40 branching-fraction points in the range $[0,2\times10^{-7}]$, with 50,000 pseudo-experiments generated at each point.
The expected $90\%$ C.L. upper limits are defined as the median limits obtained from background-only pseudo-experiments.
They are
$\mathcal{B}(\tau^- \to e^- \eta) < \upperLimitElectron$ and
$\mathcal{B}(\tau^- \to \mu^- \eta) < \upperLimitMu$.
The observed $90\%$ C.L. upper limits are
$\mathcal{B}(\tau^- \to e^- \eta) < \upperLimitElectronObs$ and
$\mathcal{B}(\tau^- \to \mu^- \eta) < \upperLimitMuObs$.
The small differences between the observed and expected limits are consistent with
statistical fluctuations in the low-background signal region.
\section{Summary}

In summary, we present a search for LFV decays $\tau^- \to e^- \eta$ and $\tau^- \to \mu^- \eta$ using a dataset
with an integrated luminosity of $428~\mathrm{fb^{-1}}$ collected by the Belle~II detector.
The observed event counts show no significant evidence for LFV, and we therefore set upper limits on the branching fractions
$\mathcal{B}(\tau^{-} \to e^{-}\eta) < \upperLimitElectronObs$ and $\mathcal{B}(\tau^{-} \to \mu^{-}\eta) < \upperLimitMuObs$.
The key results are summarized in Table~\ref{tab:results_summary}.
We set the most stringent upper limit to date on the branching fraction of the $\tau^- \to \mu^-\eta$ decay.
The sensitivity is limited by the size of the available data set and will improve as Belle II collects larger samples.

\begin{table*}[!t]
\renewcommand*{\arraystretch}{1.2}
 \centering
  \caption{Summary of the signal efficiency $\epsilon_{\mathrm{sig}}$,
  expected background yield $N_{\mathrm{bkg}}^{\mathrm{exp}}$, and observed event count $N_{\mathrm{obs}}$ for the four signal channels.
  The expected and observed upper limits on $\mathcal{B}(\tau^- \to \ell^- \eta)$ at the 90\% confidence level are obtained by combining the two $\eta$ decay channels for each lepton flavor.}
  \label{tab:results_summary}
\begingroup
\renewcommand{\arraystretch}{1.2}
\setlength{\tabcolsep}{9pt}
\begin{tabular}{@{}lcccc@{}}
  \hline\hline
    & \multicolumn{2}{c}{$\tau^- \to e^- \eta$}
    & \multicolumn{2}{c}{$\tau^- \to \mu^- \eta$} \\
  \cline{2-3}\cline{4-5}
  $\eta$ decay
    & $\gamma\gamma$
    & $\pi^+\pi^-\pi^0$
    & $\gamma\gamma$
    & $\pi^+\pi^-\pi^0$ \\
  \hline
  $\epsilon_{\mathrm{sig}}$
    & $\bdtSRAbsSigEffEG$
    & $\SRAbsSigEffEP$
    & $\bdtSRAbsSigEffMG$
    & $\SRAbsSigEffMP$ \\[2pt]
  $N_{\mathrm{bkg}}^{\mathrm{exp}}$
    & $\nExpNomEG^{\nExpErrUpEG}_{\nExpErrDnEG}$
    & $\nExpNomEP^{\nExpErrUpEP}_{\nExpErrDnEP}$
    & $\nExpNomMG^{\nExpErrUpMG}_{\nExpErrDnMG}$
    & $\nExpNomMP^{\nExpErrUpMP}_{\nExpErrDnMP}$ \\[2pt]
  $N_{\mathrm{obs}}$
    & 1 & 1 & 0 & 0 \\
  \hline
  $\mathcal{B}_{\mathrm{UL}}^{\mathrm{exp}}$ (90\% C.L.)
    & \multicolumn{2}{c}{$\upperLimitElectron$}
    & \multicolumn{2}{c}{$\upperLimitMu$} \\
  \hline
  $\mathcal{B}_{\mathrm{UL}}^{\mathrm{obs}}$ (90\% C.L.)
    & \multicolumn{2}{c}{$\upperLimitElectronObs$}
    & \multicolumn{2}{c}{$\upperLimitMuObs$} \\
  \hline\hline
\end{tabular}
\endgroup
\end{table*}

\section{Acknowledgements}

This work, based on data collected using the Belle II detector, which was built and commissioned prior to March 2019,
was supported by
Higher Education and Science Committee of the Republic of Armenia Grant No.~23LCG-1C011;
Australian Research Council and Research Grants
No.~DP200101792, %
No.~DP210101900, %
No.~DP210102831, %
No.~DE220100462, %
No.~LE210100098, %
and
No.~LE230100085; %
Austrian Federal Ministry of Education, Science and Research, 
Austrian Science Fund (FWF) Grants 
DOI:~10.55776/PAT1836324,
DOI:~10.55776/PAT1823724,
and
DOI:~10.55776/PAT3412626,
Natural Sciences and Engineering Research Council of Canada, Digital Research Alliance of Canada, and Canada Foundation for Innovation;
National Key R\&D Program of China under Contract No.~ 2022YFA1601903,
No.~2024YFA1610503, 
and 
No.~2024YFA1610504,
National Natural Science Foundation of China and Research Grants No.~11575017, 
No.~11761141009, 
No.~11705209, 
No.~11975076, 
No.~12135005, 
No.~12150004, 
No.~12161141008, 
No.~12405099, 
No.~12475093, 
and No.~12335004, 
and 
Shandong Provincial Natural Science Foundation Project~ZR2022JQ02;
the Czech Science Foundation Grant No. 22-18469S,  Regional funds of EU/MEYS: OPJAK
FORTE CZ.02.01.01/00/22\_008/0004632 
and
Charles University Grant Agency project No. 246122;
European Research Council, Seventh Framework PIEF-GA-2013-622527, 
Horizon 2020 ERC-Advanced Grants No.~267104 and No.~884719, 
Horizon 2020 ERC-Consolidator Grant No.~819127, 
Horizon 2020 Marie Sklodowska-Curie Grant Agreement No.~700525 ``NIOBE'' and 
No.~101026516, 
Horizon Europe Marie Sklodowska-Curie Staff Exchange project JENNIFER3 Grant Agreement No.~101183137 (European grants),
and
Horizon 2020 ERC Starting Grant No.~947006 ``InterLeptons'';
L’Institut National de Physique Nucl\'eaire et de Physique des
Particules (IN2P3) du CNRS under Project Identification No.
CNRS-IN2P3-14-PP-033
and L’Agence Nationale de la Recherche (ANR) under Grant No. ANR-23-CE31-
0018 and ANR-25-CE31-1333 (France);
BMFTR, DFG, HGF, MPG, the Excellence Cluster Color meets Flavor, and AvH Foundation (Germany);
Department of Atomic Energy under Project Identification No.~RTI 4002,
Department of Science and Technology,
and
UPES SEED funding programs
No.~UPES/R\&D-SEED-INFRA/17052023/01 and
No.~UPES/R\&D-SOE/20062022/06 (India);
Israel Science Foundation Grant No.~2476/17,
U.S.-Israel Binational Science Foundation Grant No.~2016113, and
Israel Ministry of Science Grant No.~3-16543;
Istituto Nazionale di Fisica Nucleare and the Research Grants BELLE2,
and
the ICSC – Centro Nazionale di Ricerca in High Performance Computing, Big Data and Quantum Computing, funded by European Union – NextGenerationEU;
Japan Society for the Promotion of Science, Grant-in-Aid for Scientific Research Grants
No.~16H03993,
No.~16H06492,
No.~16K05323,
No.~17H01133,
No.~17H05405,
No.~18K03621,
No.~18H03710,
No.~18H05226,
No.~19H00682, %
No.~20H05850,
No.~20H05858,
No.~22H00144,
No.~22K14056,
No.~22K21347,
No.~23H05433,
No.~26220706,
No.~26400255,
and
No.~26H02056,
Tau-Lepton Physics Research Center of Nagoya University,
and
the Ministry of Education, Culture, Sports, Science, and Technology (MEXT) of Japan;  
National Research Foundation (NRF) of Korea Grants
No.~2021R1-F1A-1064008,
No.~2022R1-A2C-1003993,
No.~RS-2018-NR031074,
No.~RS-2021-NR060129,
No.~RS-2024-00354342,
No.~RS-2025-02219521,
No.~RS-2026-25471491,
No.~RS-2026-25480677,
and
No.~RS-2026-25486791,
Radiation Science Research Institute,
Foreign Large-Size Research Facility Application Supporting project,
the Global Science Experimental Data Hub Center, the Korea Institute of Science and
Technology Information (K26L1M2C3)
and
KREONET/GLORIAD;
Universiti Malaya RU grant, Akademi Sains Malaysia, and Ministry of Education Malaysia;
Frontiers of Science Program Contracts
No.~FOINS-296,
No.~CB-221329,
No.~CB-236394,
No.~CB-254409,
and
No.~CB-180023, and SEP-CINVESTAV Research Grant No.~237 (Mexico);
the Polish Ministry of Science and Higher Education and the National Science Center;
the Ministry of Science and Higher Education of the Russian Federation
and
the HSE University Basic Research Program, Moscow;
University of Tabuk Research Grants
No.~S-0256-1438 and No.~S-0280-1439 (Saudi Arabia);
Slovenian Research Agency and Research Grants
No.~J1-50010
and
No.~P1-0135;
Basque Government through grant IT1977-26,Ikerbasque, Basque Foundation for Science,
State Agency for Research of the Spanish Ministry of Science, Innovation and Universities (MICIU/AEI) through
Grants No. PID2022-136510NB-C33, PID2025-174203NB-I00, and the Severo Ochoa project CEX2023-001292-S,
State Secretariat for  Telecommunications and Digital Infrastructure with reference TSI-069100-2023-0012, Spain;
The Knut and Alice Wallenberg Foundation (Sweden), Contracts No.~2021.0174, No.~2021.0299, and No.~2023.0315;
National Science and Technology Council,
and
Ministry of Education (Taiwan);
Thailand Center of Excellence in Physics;
TUBITAK ULAKBIM (Turkey);
the Science and Technology Facilities Council and the Royal Society of
the United Kingdom;
National Research Foundation of Ukraine, Project No.~2020.02/0257,
and
Ministry of Education and Science of Ukraine;
the U.S. National Science Foundation and Research Grants
No.~PHY-1913789 %
and
No.~PHY-2412002, %
and the U.S. Department of Energy and Research Awards
No.~DE-AC06-76RLO1830, %
No.~DE-SC0007983, %
No.~DE-SC0009824, %
No.~DE-SC0009973, %
No.~DE-SC0010007, %
No.~DE-SC0010073, %
No.~DE-SC0010118, %
No.~DE-SC0010504, %
No.~DE-SC0011784, %
No.~DE-SC0012704, %
No.~DE-SC0019230, %
No.~DE-SC0024505, %
No.~DE-SC0026613, %
No.~DE-SC0026215, %
No.~DE-SC0022350, %
No.~DE-SC0023470; %
and
the Vietnam Academy of Science and Technology (VAST) under Grant
No.~DL0000.05/26-27.

These acknowledgements are not to be interpreted as an endorsement of any statement made
by any of our institutes, funding agencies, governments, or their representatives.

We thank the SuperKEKB team for delivering high-luminosity collisions;
the KEK cryogenics group for the efficient operation of the detector solenoid magnet and IBBelle on site;
the KEK Computing Research Center for on-site computing support; the NII for SINET6 network support;
and the raw-data centers hosted by BNL, DESY, GridKa, IN2P3, INFN, 
and the University of Victoria.

\bibliography{references}

%apsrev4-2.bst 2019-01-14 (MD) hand-edited version of apsrev4-1.bst
%Control: key (0)
%Control: author (8) initials jnrlst
%Control: editor formatted (1) identically to author
%Control: production of article title (0) allowed
%Control: page (0) single
%Control: year (1) truncated
%Control: production of eprint (0) enabled
\begin{thebibliography}{34}%
\makeatletter
\providecommand \@ifxundefined [1]{%
 \@ifx{#1\undefined}
}%
\providecommand \@ifnum [1]{%
 \ifnum #1\expandafter \@firstoftwo
 \else \expandafter \@secondoftwo
 \fi
}%
\providecommand \@ifx [1]{%
 \ifx #1\expandafter \@firstoftwo
 \else \expandafter \@secondoftwo
 \fi
}%
\providecommand \natexlab [1]{#1}%
\providecommand \enquote  [1]{``#1''}%
\providecommand \bibnamefont  [1]{#1}%
\providecommand \bibfnamefont [1]{#1}%
\providecommand \citenamefont [1]{#1}%
\providecommand \href@noop [0]{\@secondoftwo}%
\providecommand \href [0]{\begingroup \@sanitize@url \@href}%
\providecommand \@href[1]{\@@startlink{#1}\@@href}%
\providecommand \@@href[1]{\endgroup#1\@@endlink}%
\providecommand \@sanitize@url [0]{\catcode `\\12\catcode `\$12\catcode
  `\&12\catcode `\#12\catcode `\^12\catcode `\_12\catcode `\%12\relax}%
\providecommand \@@startlink[1]{}%
\providecommand \@@endlink[0]{}%
\providecommand \url  [0]{\begingroup\@sanitize@url \@url }%
\providecommand \@url [1]{\endgroup\@href {#1}{\urlprefix }}%
\providecommand \urlprefix  [0]{URL }%
\providecommand \Eprint [0]{\href }%
\providecommand \doibase [0]{https://doi.org/}%
\providecommand \selectlanguage [0]{\@gobble}%
\providecommand \bibinfo  [0]{\@secondoftwo}%
\providecommand \bibfield  [0]{\@secondoftwo}%
\providecommand \translation [1]{[#1]}%
\providecommand \BibitemOpen [0]{}%
\providecommand \bibitemStop [0]{}%
\providecommand \bibitemNoStop [0]{.\EOS\space}%
\providecommand \EOS [0]{\spacefactor3000\relax}%
\providecommand \BibitemShut  [1]{\csname bibitem#1\endcsname}%
\let\auto@bib@innerbib\@empty
%</preamble>
\bibitem [{\citenamefont {Calibbi}\ and\ \citenamefont
  {Signorelli}(2018)}]{Calibbi:2017uvl}%
  \BibitemOpen
  \bibfield  {author} {\bibinfo {author} {\bibfnamefont {L.}~\bibnamefont
  {Calibbi}}\ and\ \bibinfo {author} {\bibfnamefont {G.}~\bibnamefont
  {Signorelli}},\ }\bibfield  {title} {\bibinfo {title} {Charged lepton flavour
  violation: an experimental and theoretical introduction},\ }\href
  {https://doi.org/10.1393/ncr/i2018-10144-0} {\bibfield  {journal} {\bibinfo
  {journal} {Riv. Nuovo Cim.}\ }\textbf {\bibinfo {volume} {41}},\ \bibinfo
  {pages} {71} (\bibinfo {year} {2018})},\ \Eprint
  {https://arxiv.org/abs/1709.00294} {arXiv:1709.00294 [hep-ph]} \BibitemShut
  {NoStop}%
\bibitem [{\citenamefont {Banerjee}\ \emph {et~al.}(2024)\citenamefont
  {Banerjee} \emph {et~al.}}]{HeavyFlavorAveragingGroupHFLAV:2024ctg}%
  \BibitemOpen
  \bibfield  {author} {\bibinfo {author} {\bibfnamefont {S.}~\bibnamefont
  {Banerjee}} \emph {et~al.} (\bibinfo {collaboration} {{Heavy Flavor Averaging
  Group (HFLAV)}}),\ }\bibfield  {title} {\bibinfo {title} {Averages of
  {$b$}-hadron, {$c$}-hadron, and {$\tau$}-lepton properties as of 2023},\
  }\href@noop {} {\  (\bibinfo {year} {2024})},\ \Eprint
  {https://arxiv.org/abs/2411.18639} {arXiv:2411.18639 [hep-ex]} \BibitemShut
  {NoStop}%
\bibitem [{\citenamefont {Benbrik}\ and\ \citenamefont
  {Chen}(2009)}]{Benbrik:2008ik}%
  \BibitemOpen
  \bibfield  {author} {\bibinfo {author} {\bibfnamefont {R.}~\bibnamefont
  {Benbrik}}\ and\ \bibinfo {author} {\bibfnamefont {C.-H.}\ \bibnamefont
  {Chen}},\ }\bibfield  {title} {\bibinfo {title} {Leptoquark on {$P \to
  \ell^{+}\nu$}, {FCNC} and {LFV}},\ }\href
  {https://doi.org/10.1016/j.physletb.2009.01.011} {\bibfield  {journal}
  {\bibinfo  {journal} {Phys. Lett. B}\ }\textbf {\bibinfo {volume} {672}},\
  \bibinfo {pages} {172} (\bibinfo {year} {2009})},\ \Eprint
  {https://arxiv.org/abs/0807.2373} {arXiv:0807.2373 [hep-ph]} \BibitemShut
  {NoStop}%
\bibitem [{\citenamefont {Blanke}\ \emph {et~al.}(2010)\citenamefont {Blanke},
  \citenamefont {Buras}, \citenamefont {Duling}, \citenamefont {Recksiegel},\
  and\ \citenamefont {Tarantino}}]{Blanke:2009am}%
  \BibitemOpen
  \bibfield  {author} {\bibinfo {author} {\bibfnamefont {M.}~\bibnamefont
  {Blanke}}, \bibinfo {author} {\bibfnamefont {A.~J.}\ \bibnamefont {Buras}},
  \bibinfo {author} {\bibfnamefont {B.}~\bibnamefont {Duling}}, \bibinfo
  {author} {\bibfnamefont {S.}~\bibnamefont {Recksiegel}},\ and\ \bibinfo
  {author} {\bibfnamefont {C.}~\bibnamefont {Tarantino}},\ }\bibfield  {title}
  {\bibinfo {title} {{FCNC} processes in the littlest {Higgs} model with
  {T-parity}: a 2009 look},\ }\href@noop {} {\bibfield  {journal} {\bibinfo
  {journal} {Acta Phys. Polon. B}\ }\textbf {\bibinfo {volume} {41}},\ \bibinfo
  {pages} {657} (\bibinfo {year} {2010})},\ \Eprint
  {https://arxiv.org/abs/0906.5454} {arXiv:0906.5454 [hep-ph]} \BibitemShut
  {NoStop}%
\bibitem [{\citenamefont {Arhrib}\ \emph {et~al.}(2010)\citenamefont {Arhrib},
  \citenamefont {Benbrik},\ and\ \citenamefont {Chen}}]{Arhrib:2009xf}%
  \BibitemOpen
  \bibfield  {author} {\bibinfo {author} {\bibfnamefont {A.}~\bibnamefont
  {Arhrib}}, \bibinfo {author} {\bibfnamefont {R.}~\bibnamefont {Benbrik}},\
  and\ \bibinfo {author} {\bibfnamefont {C.-H.}\ \bibnamefont {Chen}},\
  }\bibfield  {title} {\bibinfo {title} {Lepton flavor violating tau decays in
  type-{III} seesaw mechanism},\ }\href
  {https://doi.org/10.1103/PhysRevD.81.113003} {\bibfield  {journal} {\bibinfo
  {journal} {Phys. Rev. D}\ }\textbf {\bibinfo {volume} {81}},\ \bibinfo
  {pages} {113003} (\bibinfo {year} {2010})},\ \Eprint
  {https://arxiv.org/abs/0903.1553} {arXiv:0903.1553 [hep-ph]} \BibitemShut
  {NoStop}%
\bibitem [{\citenamefont {Bonvicini}\ \emph {et~al.}(1997)\citenamefont
  {Bonvicini} \emph {et~al.}}]{CLEO:1997gxa}%
  \BibitemOpen
  \bibfield  {author} {\bibinfo {author} {\bibfnamefont {G.}~\bibnamefont
  {Bonvicini}} \emph {et~al.} (\bibinfo {collaboration} {{CLEO}}),\ }\bibfield
  {title} {\bibinfo {title} {Search for neutrinoless {$\tau$} decays involving
  {$\pi^{0}$} or {$\eta$} mesons},\ }\href
  {https://doi.org/10.1103/PhysRevLett.79.1221} {\bibfield  {journal} {\bibinfo
   {journal} {Phys. Rev. Lett.}\ }\textbf {\bibinfo {volume} {79}},\ \bibinfo
  {pages} {1221} (\bibinfo {year} {1997})},\ \Eprint
  {https://arxiv.org/abs/hep-ex/9704010} {arXiv:hep-ex/9704010} \BibitemShut
  {NoStop}%
\bibitem [{\citenamefont {Aubert}\ \emph {et~al.}(2007)\citenamefont {Aubert}
  \emph {et~al.}}]{BaBar:2006jhm}%
  \BibitemOpen
  \bibfield  {author} {\bibinfo {author} {\bibfnamefont {B.}~\bibnamefont
  {Aubert}} \emph {et~al.} (\bibinfo {collaboration} {{BaBar}}),\ }\bibfield
  {title} {\bibinfo {title} {Search for lepton flavor violating decays
  {$\tau^\pm \to \ell^\pm \pi^0$}, {$\ell^\pm \eta$}, {$\ell^\pm
  \eta^\prime$}},\ }\href {https://doi.org/10.1103/PhysRevLett.98.061803}
  {\bibfield  {journal} {\bibinfo  {journal} {Phys. Rev. Lett.}\ }\textbf
  {\bibinfo {volume} {98}},\ \bibinfo {pages} {061803} (\bibinfo {year}
  {2007})},\ \Eprint {https://arxiv.org/abs/hep-ex/0610067}
  {arXiv:hep-ex/0610067} \BibitemShut {NoStop}%
\bibitem [{\citenamefont {Miyazaki}\ \emph {et~al.}(2007)\citenamefont
  {Miyazaki} \emph {et~al.}}]{Belle:2007cio}%
  \BibitemOpen
  \bibfield  {author} {\bibinfo {author} {\bibfnamefont {Y.}~\bibnamefont
  {Miyazaki}} \emph {et~al.} (\bibinfo {collaboration} {{Belle}}),\ }\bibfield
  {title} {\bibinfo {title} {Search for lepton flavor violating {$\tau^{-}$}
  decays into {$\ell^{-}\eta$}, {$\ell^{-}\eta^{\prime}$} and
  {$\ell^{-}\pi^{0}$}},\ }\href
  {https://doi.org/10.1016/j.physletb.2007.03.027} {\bibfield  {journal}
  {\bibinfo  {journal} {Phys. Lett. B}\ }\textbf {\bibinfo {volume} {648}},\
  \bibinfo {pages} {341} (\bibinfo {year} {2007})},\ \Eprint
  {https://arxiv.org/abs/hep-ex/0703009} {arXiv:hep-ex/0703009} \BibitemShut
  {NoStop}%
\bibitem [{\citenamefont {Abe}(2010)}]{Abe:2010gxa}%
  \BibitemOpen
  \bibfield  {author} {\bibinfo {author} {\bibfnamefont {T.}~\bibnamefont
  {Abe}} (\bibinfo {collaboration} {{Belle II}}),\ }\bibfield  {title}
  {\bibinfo {title} {{Belle II} technical design report},\ }\href@noop {} {\
  (\bibinfo {year} {2010})},\ \Eprint {https://arxiv.org/abs/1011.0352}
  {arXiv:1011.0352 [physics.ins-det]} \BibitemShut {NoStop}%
%%CITATION = ARXIV:1011.0352;%%
\bibitem [{\citenamefont {Akai}\ \emph {et~al.}(2018)\citenamefont {Akai},
  \citenamefont {Furukawa},\ and\ \citenamefont {Koiso}}]{Akai:2018mbz}%
  \BibitemOpen
  \bibfield  {author} {\bibinfo {author} {\bibfnamefont {K.}~\bibnamefont
  {Akai}}, \bibinfo {author} {\bibfnamefont {K.}~\bibnamefont {Furukawa}},\
  and\ \bibinfo {author} {\bibfnamefont {H.}~\bibnamefont {Koiso}},\ }\bibfield
   {title} {\bibinfo {title} {{SuperKEKB} collider},\ }\href
  {https://doi.org/10.1016/j.nima.2018.08.017} {\bibfield  {journal} {\bibinfo
  {journal} {Nucl. Instrum. Meth. A}\ }\textbf {\bibinfo {volume} {907}},\
  \bibinfo {pages} {188} (\bibinfo {year} {2018})},\ \Eprint
  {https://arxiv.org/abs/1809.01958} {arXiv:1809.01958 [physics.acc-ph]}
  \BibitemShut {NoStop}%
%%CITATION = ARXIV:1809.01958;%%
\bibitem [{\citenamefont {Adachi}\ \emph {et~al.}(2025)\citenamefont {Adachi}
  \emph {et~al.}}]{Belle-II:2024vuc}%
  \BibitemOpen
  \bibfield  {author} {\bibinfo {author} {\bibfnamefont {I.}~\bibnamefont
  {Adachi}} \emph {et~al.} (\bibinfo {collaboration} {{Belle II}}),\ }\bibfield
   {title} {\bibinfo {title} {Measurement of the integrated luminosity of data
  samples collected during 2019-2022 by the {Belle II} experiment},\ }\href
  {https://doi.org/10.1088/1674-1137/ad806c} {\bibfield  {journal} {\bibinfo
  {journal} {Chin. Phys. C}\ }\textbf {\bibinfo {volume} {49}},\ \bibinfo
  {pages} {013001} (\bibinfo {year} {2025})},\ \Eprint
  {https://arxiv.org/abs/2407.00965} {arXiv:2407.00965 [hep-ex]} \BibitemShut
  {NoStop}%
\bibitem [{\citenamefont {Kuhr}\ \emph {et~al.}(2019)\citenamefont {Kuhr},
  \citenamefont {Pulvermacher}, \citenamefont {Ritter}, \citenamefont {Hauth},\
  and\ \citenamefont {Braun}}]{Kuhr:2018lps}%
  \BibitemOpen
  \bibfield  {author} {\bibinfo {author} {\bibfnamefont {T.}~\bibnamefont
  {Kuhr}}, \bibinfo {author} {\bibfnamefont {C.}~\bibnamefont {Pulvermacher}},
  \bibinfo {author} {\bibfnamefont {M.}~\bibnamefont {Ritter}}, \bibinfo
  {author} {\bibfnamefont {T.}~\bibnamefont {Hauth}},\ and\ \bibinfo {author}
  {\bibfnamefont {N.}~\bibnamefont {Braun}} (\bibinfo {collaboration} {{Belle
  II Framework Software Group}}),\ }\bibfield  {title} {\bibinfo {title} {The
  {Belle II} core software},\ }\href
  {https://doi.org/10.1007/s41781-018-0017-9} {\bibfield  {journal} {\bibinfo
  {journal} {Comput. Softw. Big Sci.}\ }\textbf {\bibinfo {volume} {3}},\
  \bibinfo {pages} {1} (\bibinfo {year} {2019})},\ \Eprint
  {https://arxiv.org/abs/1809.04299} {arXiv:1809.04299 [physics.comp-ph]}
  \BibitemShut {NoStop}%
%%CITATION = ARXIV:1809.04299;%%
\bibitem [{\citenamefont {Jadach}\ \emph {et~al.}(2000)\citenamefont {Jadach},
  \citenamefont {Ward},\ and\ \citenamefont {W\c{a}s}}]{Jadach:1999vf}%
  \BibitemOpen
  \bibfield  {author} {\bibinfo {author} {\bibfnamefont {S.}~\bibnamefont
  {Jadach}}, \bibinfo {author} {\bibfnamefont {B.~F.~L.}\ \bibnamefont
  {Ward}},\ and\ \bibinfo {author} {\bibfnamefont {Z.}~\bibnamefont
  {W\c{a}s}},\ }\bibfield  {title} {\bibinfo {title} {The precision {Monte
  Carlo} event generator {KK} for two-fermion final states in {$e^+e^-$}
  collisions},\ }\href {https://doi.org/10.1016/S0010-4655(00)00048-5}
  {\bibfield  {journal} {\bibinfo  {journal} {Comput. Phys. Commun.}\ }\textbf
  {\bibinfo {volume} {130}},\ \bibinfo {pages} {260} (\bibinfo {year}
  {2000})},\ \Eprint {https://arxiv.org/abs/hep-ph/9912214}
  {arXiv:hep-ph/9912214 [hep-ph]} \BibitemShut {NoStop}%
%%CITATION = HEP-PH/9912214;%%
\bibitem [{\citenamefont {Jadach}\ \emph {et~al.}(1990)\citenamefont {Jadach},
  \citenamefont {Kuhn},\ and\ \citenamefont {W\c{a}s}}]{Jadach:1990mz}%
  \BibitemOpen
  \bibfield  {author} {\bibinfo {author} {\bibfnamefont {S.}~\bibnamefont
  {Jadach}}, \bibinfo {author} {\bibfnamefont {J.~H.}\ \bibnamefont {Kuhn}},\
  and\ \bibinfo {author} {\bibfnamefont {Z.}~\bibnamefont {W\c{a}s}},\
  }\bibfield  {title} {\bibinfo {title} {{TAUOLA}: a library of {Monte Carlo}
  programs to simulate decays of polarized tau leptons},\ }\href
  {https://doi.org/10.1016/0010-4655(91)90038-M} {\bibfield  {journal}
  {\bibinfo  {journal} {Comput. Phys. Commun.}\ }\textbf {\bibinfo {volume}
  {64}},\ \bibinfo {pages} {275} (\bibinfo {year} {1990})}\BibitemShut
  {NoStop}%
%%CITATION = CPHCB,64,275;%%
\bibitem [{\citenamefont {Sj\"{o}strand}\ \emph {et~al.}(2015)\citenamefont
  {Sj\"{o}strand}, \citenamefont {Ask}, \citenamefont {Christiansen},
  \citenamefont {Corke}, \citenamefont {Desai}, \citenamefont {Ilten},
  \citenamefont {Mrenna}, \citenamefont {Prestel}, \citenamefont {Rasmussen},\
  and\ \citenamefont {Skands}}]{Sjostrand:2014zea}%
  \BibitemOpen
  \bibfield  {author} {\bibinfo {author} {\bibfnamefont {T.}~\bibnamefont
  {Sj\"{o}strand}}, \bibinfo {author} {\bibfnamefont {S.}~\bibnamefont {Ask}},
  \bibinfo {author} {\bibfnamefont {J.~R.}\ \bibnamefont {Christiansen}},
  \bibinfo {author} {\bibfnamefont {R.}~\bibnamefont {Corke}}, \bibinfo
  {author} {\bibfnamefont {N.}~\bibnamefont {Desai}}, \bibinfo {author}
  {\bibfnamefont {P.}~\bibnamefont {Ilten}}, \bibinfo {author} {\bibfnamefont
  {S.}~\bibnamefont {Mrenna}}, \bibinfo {author} {\bibfnamefont
  {S.}~\bibnamefont {Prestel}}, \bibinfo {author} {\bibfnamefont {C.~O.}\
  \bibnamefont {Rasmussen}},\ and\ \bibinfo {author} {\bibfnamefont {P.~Z.}\
  \bibnamefont {Skands}},\ }\bibfield  {title} {\bibinfo {title} {An
  introduction to {PYTHIA} 8.2},\ }\href
  {https://doi.org/10.1016/j.cpc.2015.01.024} {\bibfield  {journal} {\bibinfo
  {journal} {Comput. Phys. Commun.}\ }\textbf {\bibinfo {volume} {191}},\
  \bibinfo {pages} {159} (\bibinfo {year} {2015})},\ \Eprint
  {https://arxiv.org/abs/1410.3012} {arXiv:1410.3012 [hep-ph]} \BibitemShut
  {NoStop}%
%%CITATION = ARXIV:1410.3012;%%
\bibitem [{\citenamefont {Lange}(2001)}]{Lange:2001uf}%
  \BibitemOpen
  \bibfield  {author} {\bibinfo {author} {\bibfnamefont {D.~J.}\ \bibnamefont
  {Lange}},\ }\bibfield  {title} {\bibinfo {title} {The {EvtGen} particle decay
  simulation package},\ }\href {https://doi.org/10.1016/S0168-9002(01)00089-4}
  {\bibfield  {journal} {\bibinfo  {journal} {Nucl. Instrum. Meth. A}\ }\textbf
  {\bibinfo {volume} {462}},\ \bibinfo {pages} {152} (\bibinfo {year}
  {2001})}\BibitemShut {NoStop}%
%%CITATION = NUIMA,A462,152;%%
\bibitem [{\citenamefont {Carloni~Calame}\ \emph {et~al.}(2012)\citenamefont
  {Carloni~Calame}, \citenamefont {Czyz}, \citenamefont {Gluza}, \citenamefont
  {Gunia}, \citenamefont {Montagna}, \citenamefont {Nicrosini}, \citenamefont
  {Piccinini}, \citenamefont {Riemann},\ and\ \citenamefont
  {Worek}}]{CarloniCalame:2011aa}%
  \BibitemOpen
  \bibfield  {author} {\bibinfo {author} {\bibfnamefont {C.~M.}\ \bibnamefont
  {Carloni~Calame}}, \bibinfo {author} {\bibfnamefont {H.}~\bibnamefont
  {Czyz}}, \bibinfo {author} {\bibfnamefont {J.}~\bibnamefont {Gluza}},
  \bibinfo {author} {\bibfnamefont {M.}~\bibnamefont {Gunia}}, \bibinfo
  {author} {\bibfnamefont {G.}~\bibnamefont {Montagna}}, \bibinfo {author}
  {\bibfnamefont {O.}~\bibnamefont {Nicrosini}}, \bibinfo {author}
  {\bibfnamefont {F.}~\bibnamefont {Piccinini}}, \bibinfo {author}
  {\bibfnamefont {T.}~\bibnamefont {Riemann}},\ and\ \bibinfo {author}
  {\bibfnamefont {M.}~\bibnamefont {Worek}},\ }\bibfield  {title} {\bibinfo
  {title} {{NNLO} massive corrections to {Bhabha} scattering and theoretical
  precision of {BabaYaga@NLO}},\ }\href
  {https://doi.org/10.1016/j.nuclphysbps.2012.02.061} {\bibfield  {journal}
  {\bibinfo  {journal} {Nucl. Phys. B Proc. Suppl.}\ }\textbf {\bibinfo
  {volume} {225-227}},\ \bibinfo {pages} {293} (\bibinfo {year} {2012})},\
  \Eprint {https://arxiv.org/abs/1112.2851} {arXiv:1112.2851 [hep-ph]}
  \BibitemShut {NoStop}%
\bibitem [{\citenamefont {Berends}\ \emph {et~al.}(1986)\citenamefont
  {Berends}, \citenamefont {Daverveldt},\ and\ \citenamefont
  {Kleiss}}]{BERENDS1986285}%
  \BibitemOpen
  \bibfield  {author} {\bibinfo {author} {\bibfnamefont {F.}~\bibnamefont
  {Berends}}, \bibinfo {author} {\bibfnamefont {P.}~\bibnamefont
  {Daverveldt}},\ and\ \bibinfo {author} {\bibfnamefont {R.}~\bibnamefont
  {Kleiss}},\ }\bibfield  {title} {\bibinfo {title} {{Monte Carlo} simulation
  of two-photon processes: {II}: complete lowest order calculations for
  four-lepton production processes in electron-positron collisions},\ }\href
  {https://doi.org/10.1016/0010-4655(86)90115-3} {\bibfield  {journal}
  {\bibinfo  {journal} {Computer Physics Communications}\ }\textbf {\bibinfo
  {volume} {40}},\ \bibinfo {pages} {285} (\bibinfo {year} {1986})}\BibitemShut
  {NoStop}%
\bibitem [{\citenamefont {Uehara}(1996)}]{Uehara:1996bgt}%
  \BibitemOpen
  \bibfield  {author} {\bibinfo {author} {\bibfnamefont {S.}~\bibnamefont
  {Uehara}},\ }\bibfield  {title} {\bibinfo {title} {{TREPS}: a {Monte-Carlo}
  event generator for two-photon processes at {$e^+e^-$} colliders using an
  equivalent photon approximation},\ }\href@noop {} {\  (\bibinfo {year}
  {1996})},\ \Eprint {https://arxiv.org/abs/1310.0157} {arXiv:1310.0157
  [hep-ph]} \BibitemShut {NoStop}%
\bibitem [{\citenamefont {Barberio}\ \emph {et~al.}(1991)\citenamefont
  {Barberio}, \citenamefont {van Eijk},\ and\ \citenamefont
  {W\c{a}s}}]{Barberio:1990ms}%
  \BibitemOpen
  \bibfield  {author} {\bibinfo {author} {\bibfnamefont {E.}~\bibnamefont
  {Barberio}}, \bibinfo {author} {\bibfnamefont {B.}~\bibnamefont {van Eijk}},\
  and\ \bibinfo {author} {\bibfnamefont {Z.}~\bibnamefont {W\c{a}s}},\
  }\bibfield  {title} {\bibinfo {title} {{PHOTOS}: a universal {Monte Carlo}
  for {QED} radiative corrections in decays},\ }\href
  {https://doi.org/10.1016/0010-4655(91)90012-A} {\bibfield  {journal}
  {\bibinfo  {journal} {Comput. Phys. Commun.}\ }\textbf {\bibinfo {volume}
  {66}},\ \bibinfo {pages} {115} (\bibinfo {year} {1991})}\BibitemShut
  {NoStop}%
%%CITATION = CPHCB,66,115;%%
\bibitem [{\citenamefont {Agostinelli}\ \emph {et~al.}(2003)\citenamefont
  {Agostinelli} \emph {et~al.}}]{Agostinelli:2002hh}%
  \BibitemOpen
  \bibfield  {author} {\bibinfo {author} {\bibfnamefont {S.}~\bibnamefont
  {Agostinelli}} \emph {et~al.} (\bibinfo {collaboration} {{GEANT4}}),\
  }\bibfield  {title} {\bibinfo {title} {{GEANT4}: a simulation toolkit},\
  }\href {https://doi.org/10.1016/S0168-9002(03)01368-8} {\bibfield  {journal}
  {\bibinfo  {journal} {Nucl. Instrum. Meth. A}\ }\textbf {\bibinfo {volume}
  {506}},\ \bibinfo {pages} {250} (\bibinfo {year} {2003})}\BibitemShut
  {NoStop}%
%%CITATION = NUIMA,A506,250;%%
\bibitem [{\citenamefont {Takahashi}\ \emph {et~al.}(2026)\citenamefont
  {Takahashi} \emph {et~al.}}]{ParticleDataGroup:2026mpi}%
  \BibitemOpen
  \bibfield  {author} {\bibinfo {author} {\bibfnamefont {F.}~\bibnamefont
  {Takahashi}} \emph {et~al.} (\bibinfo {collaboration} {{Particle Data
  Group}}),\ }\bibfield  {title} {\bibinfo {title} {{Review of Particle
  Physics}},\ }\href {https://doi.org/10.1142/s0217751x26300115} {\bibfield
  {journal} {\bibinfo  {journal} {Int. J. Mod. Phys. A}\ }\textbf {\bibinfo
  {volume} {41}},\ \bibinfo {pages} {2630011} (\bibinfo {year}
  {2026})}\BibitemShut {NoStop}%
\bibitem [{\citenamefont {Milesi}\ \emph {et~al.}(2020)\citenamefont {Milesi},
  \citenamefont {Tan},\ and\ \citenamefont {Urquijo}}]{Milesi:2020esq}%
  \BibitemOpen
  \bibfield  {author} {\bibinfo {author} {\bibfnamefont {M.}~\bibnamefont
  {Milesi}}, \bibinfo {author} {\bibfnamefont {J.}~\bibnamefont {Tan}},\ and\
  \bibinfo {author} {\bibfnamefont {P.}~\bibnamefont {Urquijo}},\ }\bibfield
  {title} {\bibinfo {title} {Lepton identification in {Belle II} using
  observables from the electromagnetic calorimeter and precision trackers},\
  }\href {https://doi.org/10.1051/epjconf/202024506023} {\bibfield  {journal}
  {\bibinfo  {journal} {EPJ Web Conf.}\ }\textbf {\bibinfo {volume} {245}},\
  \bibinfo {pages} {06023} (\bibinfo {year} {2020})}\BibitemShut {NoStop}%
\bibitem [{\citenamefont {Krohn}\ \emph {et~al.}(2020)\citenamefont {Krohn}
  \emph {et~al.}}]{Krohn:2019dlq}%
  \BibitemOpen
  \bibfield  {author} {\bibinfo {author} {\bibfnamefont {J.-F.}\ \bibnamefont
  {Krohn}} \emph {et~al.} (\bibinfo {collaboration} {{Belle II Analysis
  Software Group}}),\ }\bibfield  {title} {\bibinfo {title} {Global decay chain
  vertex fitting at {Belle II}},\ }\href
  {https://doi.org/10.1016/j.nima.2020.164269} {\bibfield  {journal} {\bibinfo
  {journal} {Nucl. Instrum. Meth. A}\ }\textbf {\bibinfo {volume} {976}},\
  \bibinfo {pages} {164269} (\bibinfo {year} {2020})},\ \Eprint
  {https://arxiv.org/abs/1901.11198} {arXiv:1901.11198 [hep-ex]} \BibitemShut
  {NoStop}%
\bibitem [{\citenamefont {Verkerke}\ and\ \citenamefont
  {Kirkby}(2003)}]{Verkerke:2003ir}%
  \BibitemOpen
  \bibfield  {author} {\bibinfo {author} {\bibfnamefont {W.}~\bibnamefont
  {Verkerke}}\ and\ \bibinfo {author} {\bibfnamefont {D.~P.}\ \bibnamefont
  {Kirkby}},\ }\bibfield  {title} {\bibinfo {title} {The {RooFit} toolkit for
  data modeling},\ }\href@noop {} {\bibfield  {journal} {\bibinfo  {journal}
  {eConf}\ }\textbf {\bibinfo {volume} {C0303241}},\ \bibinfo {pages} {MOLT007}
  (\bibinfo {year} {2003})},\ \Eprint {https://arxiv.org/abs/physics/0306116}
  {arXiv:physics/0306116} \BibitemShut {NoStop}%
\bibitem [{\citenamefont {Friedman}(2001)}]{Friedman:2001wbq}%
  \BibitemOpen
  \bibfield  {author} {\bibinfo {author} {\bibfnamefont {J.~H.}\ \bibnamefont
  {Friedman}},\ }\bibfield  {title} {\bibinfo {title} {Greedy function
  approximation: a gradient boosting machine},\ }\href
  {https://doi.org/10.1214/aos/1013203451} {\bibfield  {journal} {\bibinfo
  {journal} {Annals Statist.}\ }\textbf {\bibinfo {volume} {29}},\ \bibinfo
  {pages} {1189} (\bibinfo {year} {2001})}\BibitemShut {NoStop}%
\bibitem [{\citenamefont {Chen}\ and\ \citenamefont
  {Guestrin}(2016)}]{Chen:2016btl}%
  \BibitemOpen
  \bibfield  {author} {\bibinfo {author} {\bibfnamefont {T.}~\bibnamefont
  {Chen}}\ and\ \bibinfo {author} {\bibfnamefont {C.}~\bibnamefont
  {Guestrin}},\ }\bibfield  {title} {\bibinfo {title} {{XGBoost}: a scalable
  tree boosting system},\ }in\ \href {https://doi.org/10.1145/2939672.2939785}
  {\emph {\bibinfo {booktitle} {Proceedings of the 22nd {ACM SIGKDD}
  International Conference on Knowledge Discovery and Data Mining}}},\ \bibinfo
  {series and number} {KDD '16}\ (\bibinfo  {publisher} {ACM},\ \bibinfo
  {address} {New York, NY, USA},\ \bibinfo {year} {2016})\ pp.\ \bibinfo
  {pages} {785--794},\ \Eprint {https://arxiv.org/abs/1603.02754}
  {arXiv:1603.02754 [cs.LG]} \BibitemShut {NoStop}%
\bibitem [{\citenamefont {Punzi}(2003)}]{Punzi:2003bu}%
  \BibitemOpen
  \bibfield  {author} {\bibinfo {author} {\bibfnamefont {G.}~\bibnamefont
  {Punzi}},\ }\bibfield  {title} {\bibinfo {title} {Sensitivity of searches for
  new signals and its optimization},\ }\href@noop {} {\bibfield  {journal}
  {\bibinfo  {journal} {eConf}\ }\textbf {\bibinfo {volume} {C030908}},\
  \bibinfo {pages} {MODT002} (\bibinfo {year} {2003})},\ \Eprint
  {https://arxiv.org/abs/physics/0308063} {arXiv:physics/0308063} \BibitemShut
  {NoStop}%
\bibitem [{\citenamefont {Blum}\ \emph {et~al.}(1999)\citenamefont {Blum},
  \citenamefont {Kalai},\ and\ \citenamefont
  {Langford}}]{10.1145/307400.307439}%
  \BibitemOpen
  \bibfield  {author} {\bibinfo {author} {\bibfnamefont {A.}~\bibnamefont
  {Blum}}, \bibinfo {author} {\bibfnamefont {A.}~\bibnamefont {Kalai}},\ and\
  \bibinfo {author} {\bibfnamefont {J.}~\bibnamefont {Langford}},\ }\bibfield
  {title} {\bibinfo {title} {Beating the hold-out: bounds for {K-fold} and
  progressive cross-validation},\ }in\ \href
  {https://doi.org/10.1145/307400.307439} {\emph {\bibinfo {booktitle}
  {Proceedings of the Twelfth Annual Conference on Computational Learning
  Theory}}},\ \bibinfo {series and number} {COLT '99}\ (\bibinfo  {publisher}
  {Association for Computing Machinery},\ \bibinfo {address} {New York, NY,
  USA},\ \bibinfo {year} {1999})\ pp.\ \bibinfo {pages} {203--208}\BibitemShut
  {NoStop}%
\bibitem [{\citenamefont {Cheema}(2024)}]{Cheema:2024iek}%
  \BibitemOpen
  \bibfield  {author} {\bibinfo {author} {\bibfnamefont {P.}~\bibnamefont
  {Cheema}},\ }\bibfield  {title} {\bibinfo {title} {{Suppressing Beam
  Background and Fake Photons at {Belle II} using Machine Learning}},\ }\href
  {https://doi.org/10.1051/epjconf/202429509035} {\bibfield  {journal}
  {\bibinfo  {journal} {EPJ Web Conf.}\ }\textbf {\bibinfo {volume} {295}},\
  \bibinfo {pages} {09035} (\bibinfo {year} {2024})}\BibitemShut {NoStop}%
\bibitem [{\citenamefont {Banerjee}\ \emph {et~al.}(2008)\citenamefont
  {Banerjee}, \citenamefont {Pietrzyk}, \citenamefont {Roney},\ and\
  \citenamefont {Was}}]{Banerjee:2007is}%
  \BibitemOpen
  \bibfield  {author} {\bibinfo {author} {\bibfnamefont {S.}~\bibnamefont
  {Banerjee}}, \bibinfo {author} {\bibfnamefont {B.}~\bibnamefont {Pietrzyk}},
  \bibinfo {author} {\bibfnamefont {J.~M.}\ \bibnamefont {Roney}},\ and\
  \bibinfo {author} {\bibfnamefont {Z.}~\bibnamefont {Was}},\ }\bibfield
  {title} {\bibinfo {title} {Tau and muon pair production cross-sections in
  electron-positron annihilations at {$\sqrt{s} = 10.58\,\mathrm{GeV}$}},\
  }\href {https://doi.org/10.1103/PhysRevD.77.054012} {\bibfield  {journal}
  {\bibinfo  {journal} {Phys. Rev. D}\ }\textbf {\bibinfo {volume} {77}},\
  \bibinfo {pages} {054012} (\bibinfo {year} {2008})},\ \Eprint
  {https://arxiv.org/abs/0706.3235} {arXiv:0706.3235 [hep-ph]} \BibitemShut
  {NoStop}%
\bibitem [{\citenamefont {Banerjee}\ \emph {et~al.}(2021)\citenamefont
  {Banerjee}, \citenamefont {Biswas}, \citenamefont {Przedzinski},\ and\
  \citenamefont {Was}}]{Banerjee:2021rtn}%
  \BibitemOpen
  \bibfield  {author} {\bibinfo {author} {\bibfnamefont {S.}~\bibnamefont
  {Banerjee}}, \bibinfo {author} {\bibfnamefont {D.}~\bibnamefont {Biswas}},
  \bibinfo {author} {\bibfnamefont {T.}~\bibnamefont {Przedzinski}},\ and\
  \bibinfo {author} {\bibfnamefont {Z.}~\bibnamefont {Was}},\ }\bibfield
  {title} {\bibinfo {title} {{Monte Carlo} event generator updates, for
  {$\tau$} pair events at {Belle II} energies},\ }in\ \href@noop {} {\emph
  {\bibinfo {booktitle} {{16th International Workshop on Tau Lepton
  Physics~}}}}\ (\bibinfo {year} {2021})\ \Eprint
  {https://arxiv.org/abs/2111.05914} {arXiv:2111.05914 [hep-ph]} \BibitemShut
  {NoStop}%
\bibitem [{\citenamefont {Junk}(1999)}]{Junk:1999kv}%
  \BibitemOpen
  \bibfield  {author} {\bibinfo {author} {\bibfnamefont {T.}~\bibnamefont
  {Junk}},\ }\bibfield  {title} {\bibinfo {title} {Confidence level computation
  for combining searches with small statistics},\ }\href
  {https://doi.org/10.1016/S0168-9002(99)00498-2} {\bibfield  {journal}
  {\bibinfo  {journal} {Nucl. Instrum. Meth. A}\ }\textbf {\bibinfo {volume}
  {434}},\ \bibinfo {pages} {435} (\bibinfo {year} {1999})},\ \Eprint
  {https://arxiv.org/abs/hep-ex/9902006} {arXiv:hep-ex/9902006} \BibitemShut
  {NoStop}%
\bibitem [{\citenamefont {Moneta}\ \emph {et~al.}(2010)\citenamefont {Moneta},
  \citenamefont {Belasco}, \citenamefont {Cranmer}, \citenamefont {Kreiss},
  \citenamefont {Lazzaro}, \citenamefont {Piparo}, \citenamefont {Schott},
  \citenamefont {Verkerke},\ and\ \citenamefont {Wolf}}]{Moneta:2010pm}%
  \BibitemOpen
  \bibfield  {author} {\bibinfo {author} {\bibfnamefont {L.}~\bibnamefont
  {Moneta}}, \bibinfo {author} {\bibfnamefont {K.}~\bibnamefont {Belasco}},
  \bibinfo {author} {\bibfnamefont {K.~S.}\ \bibnamefont {Cranmer}}, \bibinfo
  {author} {\bibfnamefont {S.}~\bibnamefont {Kreiss}}, \bibinfo {author}
  {\bibfnamefont {A.}~\bibnamefont {Lazzaro}}, \bibinfo {author} {\bibfnamefont
  {D.}~\bibnamefont {Piparo}}, \bibinfo {author} {\bibfnamefont
  {G.}~\bibnamefont {Schott}}, \bibinfo {author} {\bibfnamefont
  {W.}~\bibnamefont {Verkerke}},\ and\ \bibinfo {author} {\bibfnamefont
  {M.}~\bibnamefont {Wolf}},\ }\bibfield  {title} {\bibinfo {title} {The
  {RooStats} project},\ }\href {https://doi.org/10.22323/1.093.0057} {\bibfield
   {journal} {\bibinfo  {journal} {PoS}\ }\textbf {\bibinfo {volume}
  {ACAT2010}},\ \bibinfo {pages} {057} (\bibinfo {year} {2010})},\ \Eprint
  {https://arxiv.org/abs/1009.1003} {arXiv:1009.1003 [physics.data-an]}
  \BibitemShut {NoStop}%
\end{thebibliography}%

\end{document}